\PassOptionsToPackage{nopatch=footnote}{microtype} %
\documentclass[
    acmsmall,
    screen,
    nonacm,
    ]{acmart}

\acmJournal{TQC}

\usepackage{bm}        %
\usepackage[american]{babel} %
\usepackage{dcolumn}   %
\usepackage{longtable} %
\usepackage{tikz}      %
\usetikzlibrary{decorations.pathreplacing, positioning, arrows.meta} %
\usepackage{siunitx}

\graphicspath{{figures/}}

\newcommand{\setV}{V}                              %
\newcommand{\setQ}{Q}                              %
\newcommand{\setE}{E}                              %
\newcommand{\nbr}[1]{N(#1)}                        %
\newcommand{\loc}[2]{x_{#1,#2}}                    %
\newcommand{\swapind}[1]{z_{#1}}                   %
\newcommand{\edgeact}[2]{a_{#1,#2}}               %
\newcommand{\moveind}[3]{m_{#1,#2,#3}}            %
\newcommand{\invvar}[2]{y_{#1,#2}}                %
\newcommand{\nextvar}[2]{\mathrm{next}_{#1,#2}}   %
\newcommand{\movedvar}[2]{\mathrm{moved}_{#1,#2}} %
\newcommand{\mergeind}[3]{s_{#1,#2,#3}}           %
\newcommand{\Linput}{L}                           %
\newcommand{\Lall}{L'}                             %
\newcommand{\Lgate}{L_{\mathrm{gate}}}            %
\newcommand{\Lswap}{L_{\mathrm{swap}}}            %
\newcommand{\Hmeet}{H_m}                           %
\newcommand{\Hstar}{H^*}                           %

\newcommand{\grid}[2]{\ensuremath{#1\mathord{\times}#2}}

\newcommand{\figref}[1]{\mbox{Fig.~\ref{#1}}}
\newcommand{\tabref}[1]{\mbox{Table~\ref{#1}}}
\newcommand{\secref}[1]{\mbox{Section~\ref{#1}}}

\newcommand{\appref}[1]{\mbox{Appendix~\ref{#1}}}
\renewcommand{\eqref}[1]{\mbox{Eq.~(\ref{#1})}}

\newcommand{\figpanel}[2]{Fig.~\hyperref[#1]{\ref*{#1}(#2)}}
\newcommand{\figpanels}[3]{Fig.~\hyperref[#1]{\ref*{#1}(#2)--(#3)}}
\newcommand{\figpanelNoPrefix}[2]{\hyperref[#1]{\ref*{#1}(#2)}}

\begin{document}

\title{Depth-optimal qubit routing with constraint programming}

\author{Marvin Richter}
\email{marvin.richter@chalmers.se}
\affiliation{%
    \institution{Chalmers University of Technology}
    \department{Department of Microtechnology and Nanoscience}
    \city{Gothenburg}
    \postcode{412 96}
    \country{Sweden}
}

\author{Mats Granath}
\affiliation{%
    \institution{University of Gothenburg}
    \department{Department of Physics}
    \city{Gothenburg}
    \postcode{412 96}
    \country{Sweden}
}

\author{Anton Frisk Kockum}
\email{anton.frisk.kockum@chalmers.se}
\affiliation{%
    \institution{Chalmers University of Technology}
    \department{Department of Microtechnology and Nanoscience}
    \city{Gothenburg}
    \postcode{412 96}
    \country{Sweden}
}

\renewcommand{\shortauthors}{Richter, Granath, and Frisk Kockum}

\begin{abstract}
    
    On quantum processors with limited connectivity, qubit routing inserts SWAP gates to ensure that each two-qubit gate can act on adjacent physical qubits, potentially increasing circuit depth. Since minimizing this depth increase is challenging due to a combinatorial explosion of options with growing circuit size, heuristic routing methods are widely used, but exact methods are important for benchmarking and modular solvers. 
    In this article, we show that one exact method, a published constraint-programming (CP) formulation, can count a cyclic movement of three or more qubits as one layer of parallel SWAPs even though such a layer can exchange only disjoint pairs of qubits. This formulation can therefore lead to an under-count of the depth of the returned circuit.
    We remedy this problem by characterizing the transitions that fit in a single swap layer as matchings on the coupling graph and enforcing this requirement in two matching-consistent CP formulations. We also introduce a SWAP-count tiebreaker and an additional constraint that helps the solver rule out impossible SWAP assignments sooner. 
    Through experiments on random and structured circuits, we compare these formulations, validate the minimum number of added swap layers against an independent binary integer program, and measure routing quality against the widely used heuristic SABRE. 
    On 500 square-circuit instances (up to 12 qubits and 72 CNOTs in 12 input layers), the selected CP configuration is faster than the integer program on \SI{73}{\percent} of instances, with a median paired solve-time ratio of 0.83.
    Our SABRE comparison covers 1227 random-circuit instances for which CP proves optimality on a linear array, square-lattice grids, and a distance-3 heavy-hexagon code layout. Across these instances (8--19 qubits and input depths of 5--30 layers), SABRE's realized depth is a median of \SI{48}{\percent} greater than that of the CP circuit. 
    For larger circuits, our CP model could serve as a local optimization pass, rerouting sections with many SWAPs while preserving the qubit mappings at their boundaries.
\end{abstract}

\ccsdesc[500]{Hardware~Quantum computation}
\ccsdesc[500]{Theory of computation~Constraint and logic programming}

\keywords{qubit routing, quantum layout synthesis, constraint programming, depth optimization, quantum circuit compilation}

\maketitle

\section{Introduction}
\label{sec:Introduction}

On most quantum processors, two-qubit gates act only on adjacent \emph{physical} qubits of a coupling graph, such as the square-~\cite{googleQuantumErrorCorrection2024} and heavy-hex lattices~\cite{chamberlandTopologicalSubsystemCodes2020} of superconducting devices. The same restriction holds for semiconductor spin qubits~\cite{burkardSemiconductorSpinQubits2023} and for neutral-atom arrays~\cite{saffmanQuantumInformationRydberg2010} operated without shuttling~\cite{bluvsteinQuantumProcessorBased2022}. A circuit with gates on non-adjacent \emph{logical} qubits (the qubits in the input circuit)\footnote{In qubit routing, each logical qubit occupies one physical qubit at a time. In fault-tolerant quantum computing, the term refers to a qubit encoded across multiple physical qubits using a quantum error-correcting code.} must therefore be compiled with inserted SWAP gates, which move logical qubits across the device; this compilation step is called qubit routing. Additional swap layers increase circuit depth and thus execution time, exposing the computation to further gate errors and decoherence~\cite{abadUniversalFidelityReduction2022}. Reducing routing overhead in terms of circuit depth can therefore improve circuit fidelity on near-term devices~\cite{preskillQuantumComputingNISQ2018}.

Production compilers route heuristically. SABRE~\cite{liTacklingQubitMapping2019, zouLightSABRELightweightEnhanced2024}, the default router of Qiskit~\cite{javadi-abhariQuantumComputingQiskit2024}, scales to large circuits but gives no bound on how far its result is from optimal. Exact methods formulate routing using integer programming, Boolean satisfiability (SAT), or constraint programming (CP) as in this article. These methods search for a routing and, in contrast to heuristic methods, can prove that no allowed routing has a better objective value. Due to the combinatorial explosion of routing options as the numbers of qubits and gates in the circuit increase, such methods do not scale to the circuit sizes run on current hardware, but they remain valuable in two roles. First, they provide proven optima for benchmarking heuristics. Comparisons with these optima have revealed large optimality gaps~\cite{tanOptimalityStudyExisting2021, willeMappingQuantumCircuits2019}. Second, they serve as components of scalable routers, which solve slices of a circuit~\cite{molaviQubitMappingRouting2022} or a coarsened version of it~\cite{linMLQLSMultilevelQuantum2025} to optimality. 

Constraint programming offers a natural way to model qubit routing by representing a solution as a sequence of qubit mappings and constraining which transitions between consecutive mappings are allowed. To our knowledge, the only CP formulation of depth-optimal routing for general circuits is the model of Booth~\cite{boothCPRouting}. It keeps the circuit's gate layers fixed and interleaves them with candidate swap layers. A swap layer is \emph{active} if it contains at least one SWAP, and each active layer counts as one unit of depth. The model's optimality certificate holds only if every such reported unit of depth is actually a layer of parallel SWAP gates.

However, as published, this model allows a single swap layer to encode a cyclic permutation of qubits, e.g., a rotation of the four qubits on a square of a grid. The model charges such a layer one unit of depth, but no single layer of parallel SWAPs realizes it: a triangle needs two layers, the rotation of a square three. We call this model \emph{matching-relaxed}, since it does not require a swap layer to be a matching on the coupling graph. On trees, such as a linear array or a star, every admitted swap layer is a matching and the reported depth is sound. At the greatest random-circuit depth tested on each grid, more than \SI{80}{\percent} of the optimal solutions returned by the matching-relaxed model contain a cyclic transition. For solutions with a cycle and a positive reported swap-layer count, the realized routing overhead is roughly twice that count. 
On most affected instances the reported value is the true optimum, although the returned circuit does not attain it. Comparing objective values with another exact method therefore often misses the gap.

In this article, we present a strengthened model for depth-optimal CP qubit routing that is \emph{matching-consistent}: every transition between consecutive layers, including those in parallel with a gate layer, can be realized by a single layer of parallel SWAPs. Our contributions are as follows.
\begin{itemize}
    \item We characterize the transitions that can be realized in one layer of parallel SWAPs: those whose moved qubits pair up along a matching (\secref{sec:cyclic-transitions}). The matching-relaxed model admits cyclic transitions exactly when the coupling graph contains a cycle. We measure how often these cyclic transitions occur in depth-optimal solutions and quantify their realized-depth penalty (\secref{sec:cyclic-frequency} and \appref{sec:cycle-incidence}).
    \item We give two matching-consistent formulations, one constraining each transition to be an involution and one requiring symmetric edge activation, and a variant of the involution formulation that checks only a selected subset of physical qubits (\secref{sec:cp-model}). All these formulations admit the same solutions. With symmetry breaking, the restricted involution variant and edge activation prove similar fractions of instances optimal given fixed computation time in our encoding comparison; the restricted variant is fastest more often than any other configuration. In the broader benchmark, full involution more often returns a routing with fewer active swap layers when neither approach proves optimality.
    \item Matching-consistency also lets us count SWAPs directly. As a tiebreaker among depth-optimal solutions, we minimize the number of SWAPs that cannot be merged with adjacent gates (\secref{sec:tiebreaker}).
    \item We validate the matching-consistent model against the independently formulated binary integer program of Nannicini et al.~\cite{nanniciniOptimalQubitAssignment2022}. On every random-circuit instance that both models prove optimal, they agree on the minimum number of swap layers used (\secref{sec:bip}). We use the CP model's certified optima to measure SABRE's excess depth: on instances proved optimal outside the star topology, the median SABRE circuit is $1.48$ times as deep as the circuit returned by the CP model (\secref{sec:certified-gap}).
\end{itemize}

Certified optima can inform the design of coupling graphs by showing how much depth routing adds to the same circuit on each candidate graph. Additionally, for larger circuits, a compiler could use our CP model to reoptimize sections with many SWAPs while keeping their initial and final qubit mappings fixed.

This article is organized as follows. Section~\ref{sec:background} defines the routing problem, reviews heuristic and exact routers, and explains why the matching-relaxed model admits cyclic swap layers. Section~\ref{sec:cp-model} presents our matching-consistent formulations. Section~\ref{sec:practice} measures the realized-depth penalty of cyclic transitions, compares the formulations, validates the model against an independent exact formulation, and benchmarks it against SABRE. Section~\ref{sec:conclusion} concludes and provides an outlook for future work.

\section{Background and related work}
\label{sec:background}

\subsection{The qubit routing problem}
\label{sec:routing-problem}

Given a circuit as an ordered list of gates [equivalently, a directed acyclic graph (DAG)] acting on a set of \emph{logical} qubits $\setQ$, qubit routing inserts SWAP gates such that every two-qubit gate acts on adjacent \emph{physical} qubits. The hardware is modeled as a coupling graph $G = (\setV, \setE)$ whose vertices~$\setV$ are physical qubits and whose edges $\setE$ connect qubit pairs that admit a two-qubit gate. We assume $|\setQ| = |\setV|$; this is without loss of generality, since a circuit on fewer qubits than the hardware provides can be padded with idle ancilla qubits, which participate only in SWAPs inserted during routing~\cite{boothCPRouting}.

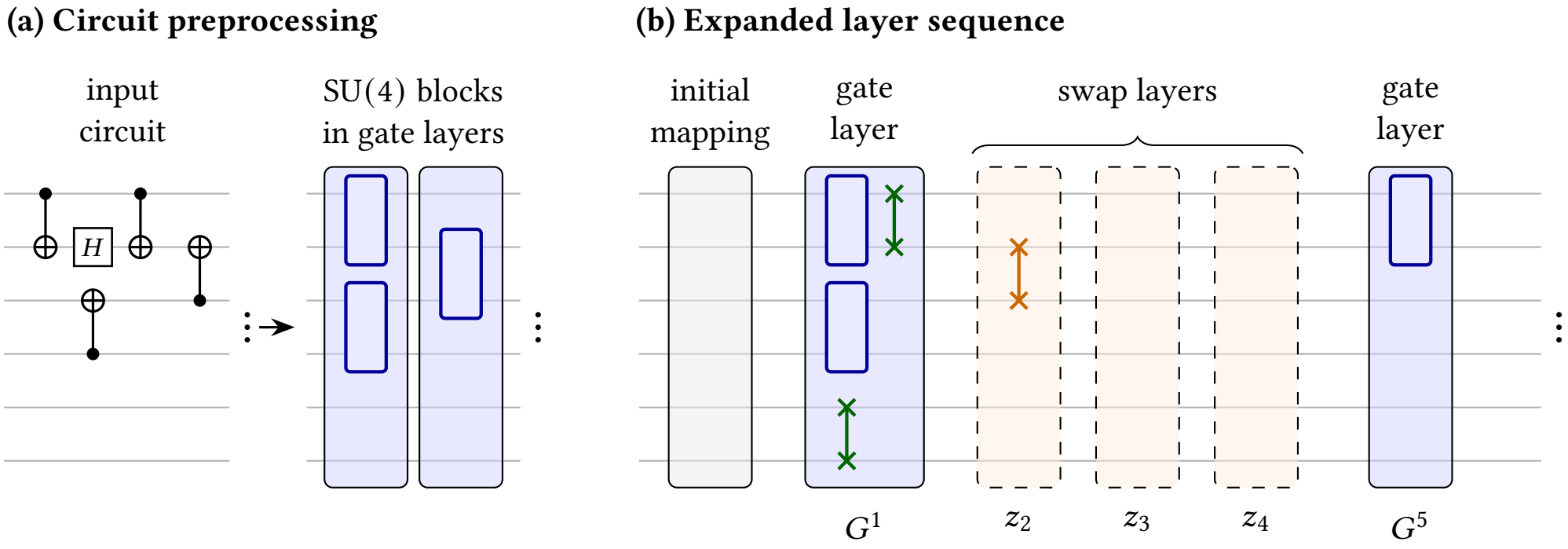
\begin{figure}
    \centering
    \begin{tikzpicture}[
            layer/.style={draw, rounded corners=2pt, minimum width=7mm, minimum height=27mm, inner sep=0pt, fill opacity=0.5},
            maplayer/.style={layer, fill=black!8},
            gatelayer/.style={layer, fill=blue!18},
            swaplayer/.style={layer, dashed, fill=orange!12},
            lbl/.style={font=\footnotesize, align=center},
            panel/.style={font=\footnotesize\bfseries, anchor=north west},
            cx/.style={line width=0.6pt},
            oneq/.style={draw, fill=white, line width=0.5pt, minimum size=3.2mm, inner sep=0pt, font=\tiny},
        ]
        \newcommand{\blk}[3]{%
            \draw[blue!60!black, fill=blue!8, line width=0.8pt, rounded corners=1pt]
            (#1-0.17,0.45*#2-0.15) rectangle (#1+0.17,0.45*#3+0.15);}
        \newcommand{\cnot}[3]{%
            \draw[cx] (#1,0.45*#2) -- (#1,0.45*#3);
            \fill (#1,0.45*#2) circle (1.5pt);
            \draw[cx, fill=white] (#1,0.45*#3) circle (2.6pt);
            \draw[cx] (#1-0.092,0.45*#3) -- (#1+0.092,0.45*#3)
            (#1,0.45*#3-0.092) -- (#1,0.45*#3+0.092);}
        \newcommand{\swp}[4]{%
            \draw[#4, line width=0.8pt] (#1,0.45*#2) -- (#1,0.45*#3);
            \foreach \w in {#2,#3} \draw[#4, line width=0.8pt]
            (#1-0.07,0.45*\w-0.07) -- (#1+0.07,0.45*\w+0.07)
            (#1-0.07,0.45*\w+0.07) -- (#1+0.07,0.45*\w-0.07);}
        \newcommand{\circuitdots}[1]{%
            \foreach \offset in {-3pt,0pt,3pt}
                \fill ([yshift=\offset]#1,1.125) circle (0.65pt);}

        \begin{scope}[xshift=-5.7cm]
            \foreach \y in {0,...,5} {
                    \draw[black!30] (-0.25,0.45*\y) -- (1.65,0.45*\y);
                    \draw[black!30] (2.3,0.45*\y) -- (4.1,0.45*\y);
                }
            \cnot{0.1}{5}{4}
            \node[oneq] at (0.5,0.45*4) {$H$};
            \cnot{0.9}{5}{4}
            \cnot{0.5}{2}{3}
            \cnot{1.4}{3}{4}
            \circuitdots{1.8}
            \draw[-{Stealth[length=2mm]}, line width=0.6pt] (1.9,1.125) -- (2.2,1.125);
            \node[gatelayer] at (2.8,1.125) {};
            \node[gatelayer] at (3.6,1.125) {};
            \blk{2.8}{4}{5}
            \blk{2.8}{2}{3}
            \blk{3.6}{3}{4}
            \circuitdots{4.25}
            \node[lbl, anchor=north] at (0.75,3.35) {input\\circuit};
            \node[lbl, anchor=north] at (3.2,3.35) {$\mathrm{SU}(4)$ blocks\\in gate layers};
            \node[panel] at (-0.35,3.95) {(a) Circuit preprocessing};
        \end{scope}
        \foreach \y in {0,...,5}
        \draw[black!30] (-0.6,0.45*\y) -- (7.0,0.45*\y);
        \node[maplayer]  (m)  at (0.0,1.125) {};
        \node[gatelayer, minimum width=10mm] (g1) at (1.3,1.125) {};
        \node[swaplayer] (s1) at (2.6,1.125) {};
        \node[swaplayer] (s2) at (3.6,1.125) {};
        \node[swaplayer] (s3) at (4.6,1.125) {};
        \node[gatelayer] (g2) at (5.9,1.125) {};
        \circuitdots{7.15}
        \blk{1.15}{4}{5}
        \blk{1.15}{2}{3}
        \blk{5.9}{4}{5}
        \swp{1.55}{4}{5}{green!40!black}
        \swp{1.15}{0}{1}{green!40!black}
        \swp{2.6}{3}{4}{orange!80!black}
        \node[lbl, anchor=north] at (0.0,3.35) {initial\\mapping};
        \node[lbl, anchor=north] at (1.3,3.35) {gate\\layer};
        \node[lbl, anchor=north] at (5.9,3.35) {gate\\layer};
        \node[lbl, anchor=north] at (3.6,3.35) {swap layers};
        \draw[decorate, decoration={brace, amplitude=4pt}]
        ([xshift=-1pt,yshift=3pt]s1.north west) -- ([xshift=1pt,yshift=3pt]s3.north east);
        \node[lbl, below=2pt of g1.south] {$G^{1}$};
        \node[lbl, below=2pt of g2.south] {$G^{5}$};
        \node[lbl, below=2pt of s1.south] {$\swapind{2}$};
        \node[lbl, below=2pt of s2.south] {$\swapind{3}$};
        \node[lbl, below=2pt of s3.south] {$\swapind{4}$};
        \node[panel] at (-0.75,3.95) {(b) Expanded layer sequence};
    \end{tikzpicture}
    \caption{Qubit routing and circuit depth.
    (a)~Preprocessing: gates on the same pair of logical qubits are consolidated into $\mathrm{SU}(4)$ blocks, which are grouped into gate layers as soon as their dependencies allow. 
    (b)~Starting from an initial mapping, the model routes the gate layers on physical qubits (horizontal lines). The expanded sequence shows gate layers $G^{1}$ and $G^{5}$ with three candidate swap layers between them, labeled by their indicators $\swapind{2}$, $\swapind{3}$, and $\swapind{4}$. SWAPs merged into a block or performed in parallel on idle qubits add no depth (green). Each active swap layer adds one unit of depth (orange).}
    \Description{Two-panel schematic. Gates are consolidated into two-qubit blocks and grouped into input layers. The routing model places candidate swap layers between those layers; merged swaps and swaps on idle qubits share a gate layer, while auxiliary swap layers add scheduled depth.}
    \label{fig:layering}
\end{figure}

We further assume that the circuit is given as consolidated $\mathrm{SU}(4)$ blocks, i.e., two-qubit gates into which neighboring gates on the same qubit pair have been merged. We group the blocks into gate layers, each consisting of blocks scheduled to act simultaneously on disjoint pairs of logical qubits. We form these layers by as-soon-as-possible (ASAP) scheduling, placing each block in the earliest layer its dependencies allow [\figpanel{fig:layering}{a}]. To execute in one time step, the blocks of a layer must act on pairwise disjoint edges of $G$, i.e., on a \emph{matching} of $G$. If a layer contains more blocks than there are edges in a maximum matching of $G$, we split it in a fixed order into consecutive layers that each satisfy this bound. The router takes the resulting sequence of gate layers as input, preserves their order, and may insert swap layers between consecutive gate layers.

Any $\mathrm{SU}(4)$ block can be synthesized from at most three two-qubit CNOT gates plus single-qubit rotations~\cite{vatanOptimalQuantumCircuits2004}. Here, depth counts each gate layer and each non-empty swap layer once, regardless of how the two-qubit blocks are decomposed. SWAPs applied in parallel with a gate layer, on qubits not involved in any of its $\mathrm{SU}(4)$ blocks, add no depth [\figpanel{fig:layering}{b}]. In addition, a SWAP applied immediately after an $\mathrm{SU}(4)$ block on the same pair of qubits can be merged into that block [\figpanel{fig:layering}{b}]. The merged block replaces the original block in the same gate layer. Like the original block, it can be synthesized with at most three CNOTs.

Some recent superconducting architectures implement arbitrary two-qubit gates natively~\cite{chenEfficientImplementationArbitrary2025, yangReconfigurableQuantumInstruction2026}. On such hardware the cost model applies directly, without the detour through CNOT synthesis: each $\mathrm{SU}(4)$ block, with or without a merged SWAP, is executed as a single native gate, so depth measured in $\mathrm{SU}(4)$ layers coincides with physical gate depth. Because native gate durations can vary with the two-qubit unitary, two-qubit layer depth is only a proxy for execution time.

Since the gate-layer schedule is fixed, we minimize depth by minimizing the number of non-empty swap layers inserted during routing. Minimizing the depth acts here as a proxy for improving circuit execution quality~\cite{Singh2026}, which in general decreases as circuits get deeper and the qubits increasingly decohere. Among solutions of minimum depth, we minimize the number of unmerged SWAP gates because executing a separate SWAP typically introduces additional error compared with idling for the same duration.

The model thus verifies the minimum layer count \emph{for the input schedule}. In our matching-consistent model (\secref{sec:cp-model}), the optimal layer count is an upper bound on the realized depth of the corresponding routed circuit. Realized depth is the critical-path length of the routed circuit. A swap layer whose SWAPs act only on qubits idle in an adjacent gate layer shares that layer's time step and adds no depth. The objective does not distinguish such layers, so solutions with the same optimal layer count can differ in realized depth. We retain the fixed gate-layer schedule of Booth's layered formulation~\cite{boothCPRouting} and strengthen its constraints. A router that can reschedule gates, for example by executing a ready gate as soon as its qubits become adjacent or by commuting gates, can return a shallower circuit than our certified optimum without contradicting it. Under identical gate-cost and SWAP-merging conventions, the minimum depth over all admissible schedules is a lower bound on the minimum layer count for the input schedule. Section~\ref{sec:certified-gap} compares the realized depths of circuits returned by our router and SABRE and examines how gate order affects that comparison on the star topology. 

\subsection{Routing methods and baselines}
\label{sec:related-work}

\subsubsection{Heuristic and learned routers}

SABRE~\cite{liTacklingQubitMapping2019} performs a bidirectional look-ahead search over SWAP candidates and, in its refined LightSABRE form~\cite{zouLightSABRELightweightEnhanced2024}, is the default router of the widely used Qiskit SDK~\cite{javadi-abhariQuantumComputingQiskit2024}; other heuristics include A*-based mapping~\cite{zulehnerEfficientMethodologyMapping2019}, the router of t$|$ket$\rangle$~\cite{sivarajahKetRangleRetargetable2020}, and approaches built on subgraph isomorphism and token swapping~\cite{siraichiQubitAllocationCombination2019}. Reinforcement-learning routers~\cite{pozziUsingReinforcementLearning2022} learn a SWAP-selection policy instead. These methods prioritize scalability without providing instance-specific optimality certificates.

\subsubsection{Exact routers}

Minimizing the SWAP count from a given initial mapping is NP-hard even on a path~\cite{itoAlgorithmicTheoryQubit2023}. The related problem of realizing a prescribed permutation in at most three layers of parallel SWAPs is NP-complete~\cite{banerjeeRoutingViaMatchings2017, kawaharaTimeComplexityPermutation2019}. Exact approaches to qubit routing use integer and pseudo-Boolean programming, (Max)SAT, SMT, planning, and constraint programming. We group these approaches by their scheduling restrictions and optimization objectives, which determine the scope of their optimality guarantees.

A first family of exact routers primarily minimizes SWAP count, from early formulations for nearest-neighbor architectures~\cite{willeOptimalSWAPGate2014, lyeDeterminingMinimalNumber2015} to symbolic mapping and search-space reduction techniques~\cite{willeMappingQuantumCircuits2019, burgholzerLimitingSearchSpace2022, pehamOptimalSubarchitecturesQuantum2023}, MaxSAT~\cite{molaviQubitMappingRouting2022}, classical planning~\cite{shaikOptimalLayoutSynthesis2023}, and SAT~\cite{shaikOptimalLayoutSynthesis2024}; Wagner et al.~\cite{wagnerImprovingQuantumComputation2022} trade the global guarantee for speed by decomposing the problem into a binary allocation program and token swapping.
A second family supports depth minimization while scheduling gates subject to the circuit's dependency DAG rather than a fixed layering, using SMT~\cite{tanOptimalLayoutSynthesis2020, linScalableOptimalLayout2023}.
The third family, to which this work belongs, takes the gate-layer schedule as input, which reduces the search space by excluding alternative gate schedules, and interleaves it with candidate swap layers (\secref{sec:routing-problem}). This family contains the integer programs of Boccia et al.~\cite{bocciaSwapMinimizationNearest2019} and Nannicini et al.~\cite{nanniciniOptimalQubitAssignment2022}, and the CP model of Booth~\cite{boothCPRouting}, on which we build.
In earlier CP work, Booth et al.~\cite{boothComparingIntegratingConstraint2018} minimize the total execution time (makespan) of compiled quantum approximate optimization algorithm (QAOA) circuits, combining CP with temporal planning.

\subsubsection{Choice of baselines} 

We benchmark our CP approach against SABRE, the router a practitioner obtains from Qiskit (\secref{sec:certified-gap}), and against two exact formulations: the matching-relaxed model of Booth~\cite{boothCPRouting} and the binary integer program (BIP) of Nannicini et al.~\cite{nanniciniOptimalQubitAssignment2022}, the closest independent formulation of the same fixed-schedule problem (\secref{sec:bip}). In Booth's benchmark, the BIP was the faster of the two integer programs on grid topologies under the same CP-SAT solver~\cite{perronCPSAT2025}~\cite[Fig.~3b]{boothCPRouting}. We do not benchmark against the other exact routers:
the swap-count methods optimize a different objective, while the reordering methods allow different schedules, so their reported optima do not provide a direct equality check for our formulation.

\subsection{The matching-relaxed constraint programming model}
\label{sec:booth-model}

We recap the matching-relaxed model of Booth~\cite{boothCPRouting}, retaining its notation for the matching-consistent formulations we introduce in \secref{sec:cp-model}.

\subsubsection{Formulation}

The model interleaves the circuit's gate layers with a fixed number of candidate swap layers (see \appref{app:horizon} for how this number is chosen): between every pair of consecutive gate layers it inserts auxiliary layers in which qubits may move along edges of the coupling graph $G$. Let $\Linput$ denote the gate layers of the input circuit and, for each $l\in\Linput$, let $G^l$ be the set of its two-qubit gates, each a pair $(p,q)$ of logical qubits. Inserting candidate swap layers gives the expanded sequence~$\Lall$, partitioned into the gate layers $\Lgate$, which hold the input layers in order, and the swap layers $\Lswap$ [\figpanel{fig:layering}{b}]. The model uses a single family of decision variables, $\loc{q}{l} \in \setV$, specifying the physical qubit to which logical qubit~$q\in\setQ$ is assigned in layer $l\in\Lall$. Booth~\cite{boothCPRouting} gives two variants of the model; we build on the general-architecture one, which expresses adjacency through \texttt{table} constraints~\cite{rossiHandbookConstraintProgramming2007} over an explicit arc set rather than the absolute-value constraints of the linear-array model. Writing~$A = \{(u,v),(v,u) : \{u,v\}\in\setE\}$ for the set of arcs (each edge in both directions) and $\nbr{v}$ for the neighbors of $v$ in $G$, the general-architecture model is constrained as follows (see \figref{fig:routing-constraints}).

\begin{figure}[tb]
    \centering
\colorlet{operation}{blue!60!black}
\tikzset{
  title/.style={anchor=west,font=\bfseries\fontsize{9}{10}\selectfont},
  lefttext/.style={anchor=west},
  vertex/.style={circle,draw=black!70,fill=white,minimum size=4.2mm,inner sep=0pt},
  used/.style={draw=operation,line width=1.15pt},
  move/.style={-{Stealth[length=1.35mm]},draw=black!65,thin}
}
\newcommand{\placement}[3]{%
  \begin{scope}[xshift=#1mm]
    \draw[black!45] (-4,14) rectangle (4,21);
    #3
    \foreach \occupant/\v/\xx/\yy/\dy in #2 {
      \node[vertex] at (\xx,\yy) {$\occupant$};
      \node[font=\scriptsize,text=black!75] at (\xx,\yy+\dy) {\v};
    }
  \end{scope}
}
\newcommand{\gateedge}{\draw[used] (-4,14)--(4,14);}
\newcommand{\swapedges}{\foreach \xx in {-4,4} \draw[used] (\xx,14)--(\xx,21);}
\def\initialmap{a/1/-4/14/-3.6,b/2/4/14/-3.6,c/3/-4/21/3.6,d/4/4/21/3.6}
\def\mergedmap{b/1/-4/14/-3.6,a/2/4/14/-3.6,c/3/-4/21/3.6,d/4/4/21/3.6}
\def\finalmap{c/1/-4/14/-3.6,d/2/4/14/-3.6,b/3/-4/21/3.6,a/4/4/21/3.6}
\begin{tikzpicture}[x=1mm,y=-1mm,font=\fontsize{8.5}{10}\selectfont,inner sep=0pt]
\tikzset{table placement/.style={yshift=-3mm}}
\node[title] at (0,4) {(a) Gate layer $l$};
\placement{20}{\initialmap}{\gateedge}

\node[lefttext] at (1,17.5) {$\loc{a}{l}=1$};
\begin{scope}[table placement]
\node at (5,28.5) {$q$};
\foreach \q/\row in {a/34,b/39,c/44,d/49}
  \node at (5,\row) {$\q$};
\node at (20,28.5) {$\loc{q}{l}$};
\draw[black!45,line width=.35pt] (2.9,31)--(26.1,31);
\foreach \v/\row in {1/34,2/39,3/44,4/49}
  \node at (20,\row) {$\v$};
\draw[operation] (23,34)--(25,34)--(25,39)--(23,39);
\end{scope}

\begin{scope}[xshift=35mm]
  \colorlet{operation}{green!40!black}
  \node[title,anchor=center] at (22,4) {(b) Gate-parallel transition $l\to l+1$};
  \placement{15}{\initialmap}{\gateedge}
  \placement{33}{\mergedmap}{\gateedge}
  \draw[move] (22,17.5)--(26,17.5);

  \begin{scope}[table placement]
  \node at (15,28.5) {$\loc{q}{l}$};
  \node at (33,28.5) {$\loc{q}{l+1}$};
  \draw[black!45,line width=.35pt] (8.9,31)--(39.1,31);
  \foreach \src/\dest/\row in {1/2/34,2/1/39,3/3/44,4/4/49}{
    \node at (15,\row) {$\src$};
    \node at (33,\row) {$\dest$};
    \draw[move] (21,\row)--(27,\row);
  }
  \draw[operation] (36,34)--(38,34)--(38,39)--(36,39);
  \end{scope}

\end{scope}
\begin{scope}[xshift=84mm]
  \colorlet{operation}{orange!80!black}
  \node[title,anchor=center] at (24.5,4) {(c) Swap transition $l+1\to l+2$};
  \placement{15}{\mergedmap}{\swapedges}
  \placement{33}{\finalmap}{\swapedges}
  \draw[move] (22,17.5)--(26,17.5);

  \begin{scope}[table placement]
  \node at (15,28.5) {$\loc{q}{l+1}$};
  \node at (33,28.5) {$\loc{q}{l+2}$};
  \draw[black!45,line width=.35pt] (8.9,31)--(39.1,31);
  \foreach \src/\dest/\row in {2/4/34,1/3/39,3/1/44,4/2/49}{
    \node at (15,\row) {$\src$};
    \node at (33,\row) {$\dest$};
    \draw[move] (21,\row)--(27,\row);
  }
  \draw[operation] (36,34)--(40,34)--(40,49)--(36,49);
  \draw[operation] (36,39)--(38,39)--(38,44)--(36,44);
\node at (24,54) {$\swapind{l+1}=1$};
  \end{scope}
\end{scope}
\end{tikzpicture}
    \caption{Routing constraints on a four-qubit square. Each entry $\loc{q}{l}$ gives the numbered vertex occupied by logical qubit $q$ in layer $l$.
(a) Read down the column. All entries are distinct (\textsc{All-Diff}), and gate operands $a,b$ occupy adjacent vertices 1 and 2 (\textsc{Gates}).
(b) Read across each row. A qubit stays or moves one edge (\textsc{Moves}). The gate operands may stay or exchange with each other (\textsc{Merge}).
(c) Movement activates the swap layer (\textsc{Swaps}). New: Matching-consistency requires a reverse move for each move. The brackets pair rows $a,d$ and $b,c$.}
    \Description{The square shows logical qubits a and b on adjacent vertices 1 and 2. They exchange across the gate-parallel transition. In the next transition, two disjoint SWAPs exchange the occupants of vertices 1 and 3 and of vertices 2 and 4. The table gives the physical qubit of each logical qubit before and after each exchange.}
    \label{fig:routing-constraints}
\end{figure}

\begin{description}
    \item[\textsc{All-Diff}] In every layer, distinct logical qubits occupy distinct physical qubits:
          \begin{equation}
              \mathtt{alldifferent}\bigl(\{\loc{1}{l}, \dots, \loc{|\setQ|}{l}\}\bigr) \qquad \forall l \in \Lall. \label{eq:alldiff}
          \end{equation}
    This constraint makes $\loc{q}{l}$ a bijective logical-to-physical qubit mapping.
    
    \item[\textsc{Gates}] The central task of qubit routing is to bring the operands of each two-qubit gate onto adjacent physical qubits by the time the gate executes. In CP, this can be enforced using the \texttt{table} constraint: we define a set of possible pairs, the arc set $A$, and ensure the executability of gates by restricting the assigned pair of physical qubits to this set in layer $l$.
          \begin{equation}
              \mathrm{table}\bigl((\loc{p}{l}, \loc{q}{l}),\, A\bigr) \qquad \forall l \in \Lgate,\ \forall (p,q) \in G^l. \label{eq:gates}
          \end{equation}
          
    \item[\textsc{Moves}] Between consecutive layers, each logical qubit either stays put or moves to an adjacent physical qubit:
          \begin{equation}
              \mathrm{table}\bigl((\loc{q}{l}, \loc{q}{l+1}),\, A \cup \{(i,i) : i \in \setV\}\bigr) \qquad \forall q \in \setQ,\ \forall l \in \Lall \setminus \{\text{last}\}. \label{eq:moves}
          \end{equation}
    Again, a table constraint is used, here limiting the before and after position of a logical qubit to the arc set extended by the self-arcs.
    
    \item[\textsc{Merge}] As described in \secref{sec:routing-problem}, we assume that a SWAP gate can be merged into an adjacent $\mathrm{SU}(4)$ block. The model therefore distinguishes between a transition from a gate layer $l\in\Lgate$ to layer $l+1$, which we call a \emph{gate-parallel transition}, and swap transitions. In a gate-parallel transition, the two qubits of each gate in $G^l$ may only stay in place or exchange physical qubits with \emph{each other}; neither may be carried off by a swap with another qubit:
          \begin{equation}
              \loc{q}{l} = \loc{q}{l+1} \ \lor\ \loc{q}{l} = \loc{p}{l+1} \qquad \forall l \in \Lgate,\ \forall (p,q) \in G^l. \label{eq:merge}
          \end{equation}
    We impose this constraint for both orderings of the qubits in each gate.
    \item[\textsc{Swaps}] A binary indicator $\swapind{l}\in\{0,1\}$ marks each swap layer as active or idle, tied to whether any movement occurs in it:
          \begin{equation}
              \swapind{l}\,|\setQ| \ \geq\ \bigl|\loc{q}{l} - \loc{q}{l+1}\bigr| \qquad \forall l \in \Lswap,\ \forall q \in \setQ. \label{eq:swaps}
          \end{equation}
          A gate-parallel transition carries no indicator and is free of depth: under the $\mathrm{SU}(4)$ cost model, a matching of SWAPs there costs nothing, each SWAP being either merged into a gate or applied in parallel on idle qubits.
\end{description}

The objective minimizes the scheduled layer count. The gate layers are fixed, so the model minimizes the number of active swap layers,
\begin{equation}
    \min \sum_{l \in \Lswap} \swapind{l}. \label{eq:objective}
\end{equation}
This objective measures depth because the model assumes that \emph{each active swap layer contributes exactly one unit of depth}, i.e., that every active swap layer can be realized by a single layer of parallel SWAP gates. In \secref{sec:cyclic-transitions}, we illustrate when this \emph{unit-depth interpretation} breaks down.

The original model also orders the $\swapind{l}$ within each block of swap layers,
\begin{equation}
    \swapind{l} \ \geq\ \swapind{l+1} \qquad \forall l \in \Lswap \text{ with } l+1 \in \Lswap. \label{eq:symmetry}
\end{equation}
The constraint reduces the search space by requiring all active swap layers to come before any idle ones within each block. Nannicini et al.~\cite{nanniciniOptimalQubitAssignment2022} introduced this form of symmetry breaking and Booth~\cite{boothCPRouting} adopted it. It is not needed for correctness, but it improves solver performance.

\subsubsection{Cyclic transitions and swap-layer depth}
\label{sec:cyclic-transitions}

\begin{figure}
    \centering
    \begin{tikzpicture}[
            pq/.style={circle, draw, fill=white, minimum size=6mm, inner sep=0pt, font=\footnotesize},
            cpl/.style={black!20, line width=1.5pt},
            mv/.style={-{Latex[length=1.8mm, width=1.5mm]}, line width=1.1pt, orange!80!black, shorten <=3.3mm, shorten >=3.3mm},
            sw/.style={-{Latex[length=1.8mm, width=1.5mm]}, line width=1.1pt, blue!60!black, shorten <=3.3mm, shorten >=3.3mm},
            lbl/.style={font=\footnotesize, align=center},
            tok/.style={font=\scriptsize},
            wire/.style={black!45},
        ]
        \newcommand{\wy}[1]{2.1333-0.5333*#1}
        \newcommand{\swapgate}[3]{%
            \draw[line width=0.6pt] (#1,\wy{#2}) -- (#1,\wy{#3});
            \foreach \w in {#2,#3} \draw[line width=0.6pt]
            (#1-0.06,\wy{\w}-0.06) -- (#1+0.06,\wy{\w}+0.06)
            (#1-0.06,\wy{\w}+0.06) -- (#1+0.06,\wy{\w}-0.06);}
        \newcommand{\wires}[4]{%
            \foreach \i in {1,...,4} {\draw[wire] (#1,\wy{\i}) -- (#2,\wy{\i});
                    \node[font=\scriptsize, black!55, anchor=east] at (#1-0.25,\wy{\i}) {$p_{\i}$};}
            \foreach \t [count=\i] in {#3} \node[tok, anchor=east] at (#1,\wy{\i}) {$\t$};
            \foreach \t [count=\i] in {#4} \node[tok, anchor=west] at (#2,\wy{\i}) {$\t$};}
        \begin{scope}
            \foreach \n/\x/\y in {1/0/1.6, 2/1.6/1.6, 3/1.6/0, 4/0/0} \coordinate (b\n) at (\x,\y);
            \draw[cpl] (b1) -- (b2) -- (b3) -- (b4) -- cycle;
            \draw[mv] (b1) to[bend left=30] (b2);
            \draw[mv] (b2) to[bend left=30] (b3);
            \draw[mv] (b3) to[bend left=30] (b4);
            \draw[mv] (b4) to[bend left=30] (b1);
            \foreach \n in {1,...,4} \node[pq] at (b\n) {$p_{\n}$};
            \wires{2.8}{4.2}{a,b,c,d}{d,a,b,c}
            \swapgate{3.1}{3}{4}
            \swapgate{3.5}{2}{3}
            \swapgate{3.9}{1}{2}
            \node[lbl, anchor=south, font=\footnotesize\bfseries\boldmath] at (2.15,2.1) {(a) $4$-cycle: $\swapind{l}=1$, depth $3$};
        \end{scope}
        \begin{scope}[xshift=6.4cm]
            \foreach \n/\x/\y in {1/0/1.6, 2/1.6/1.6, 3/1.6/0, 4/0/0} \coordinate (a\n) at (\x,\y);
            \draw[cpl] (a1) -- (a2) -- (a3) -- (a4) -- cycle;
            \draw[sw] (a1) to[bend left=30] (a2);
            \draw[sw] (a2) to[bend left=30] (a1);
            \draw[sw] (a4) to[bend left=30] (a3);
            \draw[sw] (a3) to[bend left=30] (a4);
            \foreach \n in {1,...,4} \node[pq] at (a\n) {$p_{\n}$};
            \wires{2.8}{4.2}{a,b,c,d}{b,a,d,c}
            \swapgate{3.5}{1}{2}
            \swapgate{3.5}{3}{4}
            \node[lbl, anchor=south, font=\footnotesize\bfseries\boldmath] at (2.15,2.1) {(b) Matching: $\swapind{l}=1$, depth $1$};
        \end{scope}
    \end{tikzpicture}
    \caption{Two candidate swap layers on a square of the coupling graph (gray), both admitted by \textsc{All-Diff} and \textsc{Moves} and both charged one unit of depth as $\swapind{l}=1$. In the movement graph, each arrow points from a moved qubit's original vertex to its destination. Beside each graph is a shortest SWAP circuit realizing the transition, with logical qubits $a,\dots,d$ on $p_1,\dots,p_4$. (a)~A one-step rotation: every qubit advances to a neighbor but none moves back, so $\pi_l$ is not an involution and needs three sequential swap layers. (b)~Two parallel SWAPs: each move is paired with an opposite one, the moved pairs form a matching, and one swap layer realizes the transition.}
    \Description{A square coupling graph admits a directed four-cycle in panel (a) and two disjoint swaps in panel (b). Both activate one model swap layer. The four-cycle requires three sequential layers, while the disjoint swaps execute in one layer.}
    \label{fig:cycle-vs-matching}
\end{figure}
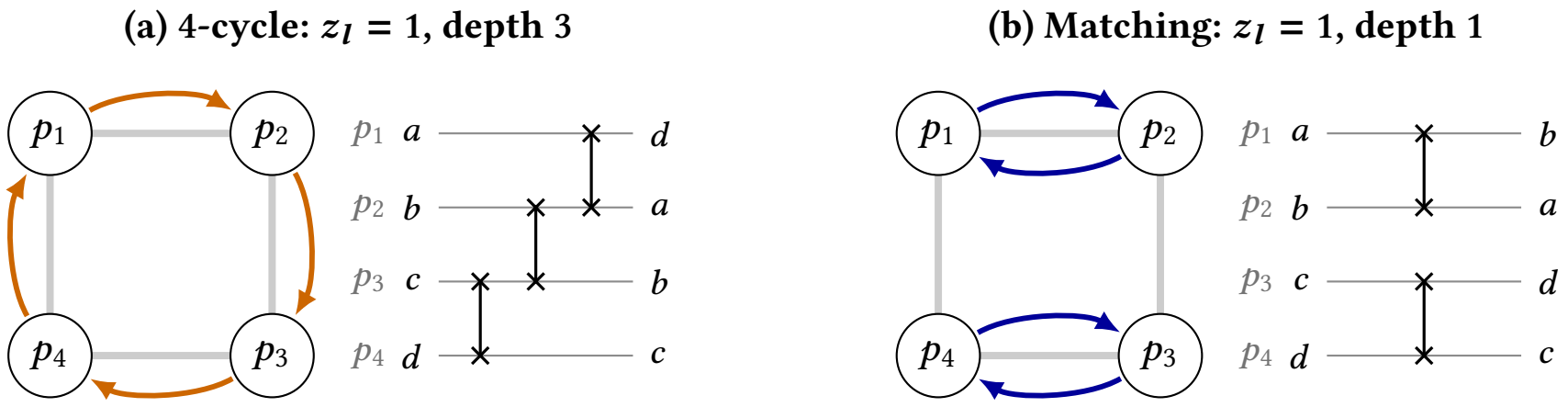

Figure~\ref{fig:cycle-vs-matching} shows two transitions on a four-qubit square that the matching-relaxed model charges as one active swap layer. In both, each qubit moves to a distinct neighboring vertex, satisfying \textsc{All-Diff} [\eqref{eq:alldiff}] and \textsc{Moves} [\eqref{eq:moves}]. The four-qubit rotation in \figpanel{fig:cycle-vs-matching}{a} requires three sequential SWAP layers. In \figpanel{fig:cycle-vs-matching}{b}, the two disjoint SWAPs run in parallel.

The difference is whether each move is reciprocated. Let $\pi_l(v)$ denote the destination of the qubit occupying physical qubit $v$ in layer $l$. A SWAP that moves the occupant of $u$ to $v$ also moves the occupant of $v$ to $u$. Conversely, if every move is reciprocated, the moved qubits exchange in disjoint pairs, and \textsc{Moves} places each pair on a coupling edge. Thus a transition satisfying \textsc{Moves} fits in one SWAP layer exactly when $\pi_l$ is an involution.

A permutation cycle of length three or more traces a cycle in the coupling graph. If the shortest cycle in the coupling graph has length $g$, a one-step rotation of a single cycle of length $k$ requires between $g-1$ and $k-1$ swap layers (\appref{app:cyclic-perms}). When the rotated cycle is itself a shortest cycle, it therefore takes exactly $k-1$ layers. In \appref{sec:cycle-incidence}, we show that such cycles are common in the depth-optimal solutions returned by the matching-relaxed model. \secref{sec:cyclic-frequency} measures their effect on realized circuit depth by comparing the matching-relaxed and matching-consistent models.

\section{A matching-consistent model}
\label{sec:cp-model}
In this section, we add the reciprocity condition established in \secref{sec:cyclic-transitions} into the matching-relaxed model of \secref{sec:booth-model}. Requiring every move to be reciprocated ensures that the exchanged pairs form a matching in every transition, including gate-parallel transitions. We give two formulations of the resulting \emph{matching-consistent} model. The \emph{involution} formulation (\secref{sec:involution}) uses two families of auxiliary variables to record, for each physical qubit, its occupant and that occupant's destination. With these destinations available, we can express reciprocity directly: the destination of the destination must be the starting physical qubit. In the \emph{edge-activation} formulation (\secref{sec:edge-activation}), a qubit moving along an arc activates the corresponding coupling edge. On every active edge, we require movement in both directions, so a second qubit must traverse the reverse arc in the same transition.

Within the involution formulation, we show that it suffices to enforce reciprocity on a feedback vertex set of the coupling graph, i.e., a set of vertices whose removal leaves the graph acyclic. The restricted variant and the two full formulations admit the same routings. Their variables and constraints differ, however, and \secref{sec:encoding-ablation} shows that formulation size alone does not explain the observed differences in solve time. In all three cases, we can count the moving qubit pairs in each transition and use this count to break ties among depth-optimal solutions (\secref{sec:tiebreaker}).

\subsection{Involution formulation}
\label{sec:involution}

\subsubsection{The new constraint}

The involution formulation represents $\pi_l$ explicitly, so we can impose the involution condition directly: applying it twice must return every physical qubit to itself. The main decision variables $\loc{q}{l}\in\setV$ give the physical qubit of each logical qubit; to read off $\pi_l(v)$, the model also needs the converse, the logical qubit on $v$. Consequently, we add inverse variables $\invvar{v}{l}\in\setQ$, linked to the location variables by the standard channeling constraint~\cite{chengIncreasingConstraintPropagation1999}
\begin{equation}
    \invvar{v}{l} = q \iff \loc{q}{l} = v \qquad \forall v\in\setV,\ q\in\setQ,\ l\in\Lall. \label{eq:channel}
\end{equation}
The destination of the logical qubit occupying physical qubit $v$ in layer $l$ is
\begin{equation}
    \nextvar{v}{l} = \loc{\invvar{v}{l}}{l+1} \in \setV, \label{eq:next}
\end{equation}
so that $v\mapsto\nextvar{v}{l}$ is exactly $\pi_l$.

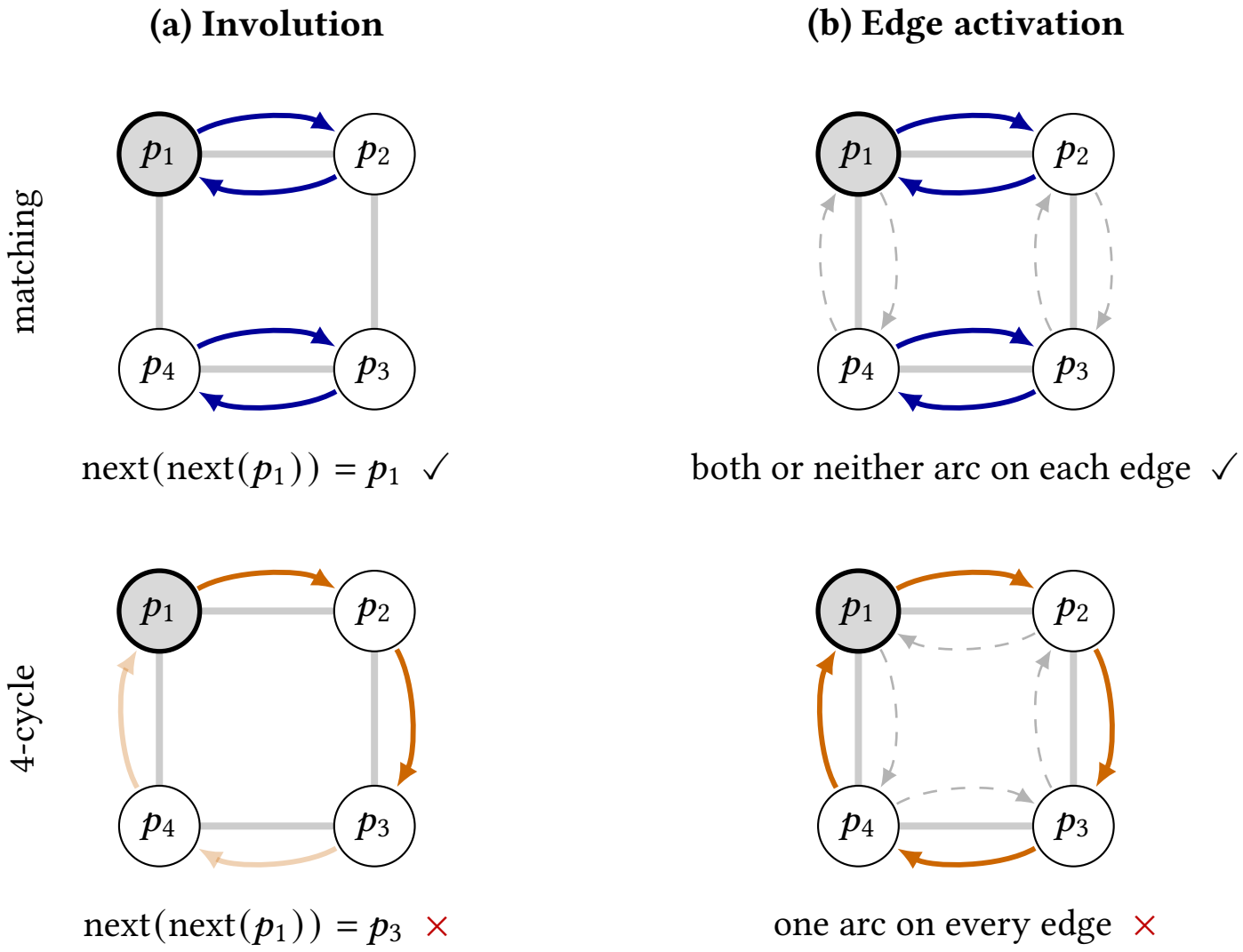
\begin{figure}
    \centering
    \begin{tikzpicture}[
            pq/.style={circle, draw, fill=white, minimum size=6mm, inner sep=0pt, font=\footnotesize},
            fvs/.style={pq, fill=black!15, line width=1pt},
            cpl/.style={black!20, line width=1.5pt},
            mv/.style={-{Latex[length=1.8mm, width=1.5mm]}, line width=1.1pt, orange!80!black, shorten <=3.3mm, shorten >=3.3mm},
            sw/.style={-{Latex[length=1.8mm, width=1.5mm]}, line width=1.1pt, blue!60!black, shorten <=3.3mm, shorten >=3.3mm},
            off/.style={-{Latex[length=1.4mm, width=1.2mm]}, line width=0.5pt, black!30, dashed, shorten <=3.3mm, shorten >=3.3mm},
            faded/.style={opacity=0.3},
            lbl/.style={font=\footnotesize, align=center},
            bad/.style={font=\small, red!75!black},
        ]
        \newcommand{\sq}[1]{%
            \foreach \n/\x/\y in {1/0/1.6, 2/1.6/1.6, 3/1.6/0, 4/0/0} \coordinate (#1\n) at (\x,\y);
            \draw[cpl] (#11) -- (#12) -- (#13) -- (#14) -- cycle;}
        \newcommand{\qubits}[1]{%
            \node[fvs] at (#11) {$p_1$};
            \foreach \n in {2,3,4} \node[pq] at (#1\n) {$p_{\n}$};}
        \node[lbl, rotate=90] at (-1.0,0.8) {matching};
        \begin{scope}
            \sq{a}
            \draw[sw] (a1) to[bend left=30] (a2);  \draw[sw] (a2) to[bend left=30] (a1);
            \draw[sw] (a3) to[bend left=30] (a4);  \draw[sw] (a4) to[bend left=30] (a3);
            \qubits{a}
            \node[lbl] at (0.8,-0.75) {$\mathrm{next}(\mathrm{next}(p_1)) = p_1$ \ $\checkmark$};
        \end{scope}
        \begin{scope}[xshift=5.2cm]
            \sq{b}
            \draw[sw] (b1) to[bend left=30] (b2);  \draw[sw] (b2) to[bend left=30] (b1);
            \draw[sw] (b3) to[bend left=30] (b4);  \draw[sw] (b4) to[bend left=30] (b3);
            \draw[off] (b2) to[bend left=30] (b3); \draw[off] (b3) to[bend left=30] (b2);
            \draw[off] (b4) to[bend left=30] (b1); \draw[off] (b1) to[bend left=30] (b4);
            \qubits{b}
            \node[lbl] at (0.8,-0.75) {both or neither arc on each edge \ $\checkmark$};
        \end{scope}
        \node[lbl, rotate=90] at (-1.0,-2.6) {$4$-cycle};
        \begin{scope}[yshift=-3.4cm]
            \sq{c}
            \draw[mv] (c1) to[bend left=30] (c2);
            \draw[mv] (c2) to[bend left=30] (c3);
            \draw[mv, faded] (c3) to[bend left=30] (c4);
            \draw[mv, faded] (c4) to[bend left=30] (c1);
            \qubits{c}
            \node[lbl] at (0.8,-0.75) {$\mathrm{next}(\mathrm{next}(p_1)) = p_3$ \ \textcolor{red!75!black}{$\times$}};
        \end{scope}
        \begin{scope}[xshift=5.2cm, yshift=-3.4cm]
            \sq{d}
            \draw[mv] (d1) to[bend left=30] (d2);  \draw[off] (d2) to[bend left=30] (d1);
            \draw[mv] (d2) to[bend left=30] (d3);  \draw[off] (d3) to[bend left=30] (d2);
            \draw[mv] (d3) to[bend left=30] (d4);  \draw[off] (d4) to[bend left=30] (d3);
            \draw[mv] (d4) to[bend left=30] (d1);  \draw[off] (d1) to[bend left=30] (d4);
            \qubits{d}
            \node[lbl] at (0.8,-0.75) {one arc on every edge \ \textcolor{red!75!black}{$\times$}};
        \end{scope}
        \node[lbl, anchor=south, font=\footnotesize\bfseries] at (0.8,2.3) {(a) Involution};
        \node[lbl, anchor=south, font=\footnotesize\bfseries] at (6.0,2.3) {(b) Edge activation};
    \end{tikzpicture}
    \caption{The two transitions of \figref{fig:cycle-vs-matching} as seen by the matching-consistent formulations. 
    (a)~Involution formulation: following $\mathrm{next}$ twice from $p_1$ returns to $p_1$ for the matching but reaches $p_3$ for the $4$-cycle, violating~\eqref{eq:involution}. Every cycle in the square passes through $p_1$ (shaded), so checking it suffices. 
    (b)~Edge-activation formulation: each edge carries one arc indicator per direction (dashed gray: off). The matching switches on both arcs of every edge it uses, satisfying~\eqref{eq:arc-sym}; the $4$-cycle switches on one arc of every edge and violates it four times.}
    \Description{Two columns test a matching and a four-cycle on a square. Applying the destination map twice accepts the matching and rejects the cycle. Requiring equal activation of opposite arcs produces the same distinction.}
    \label{fig:formulations}
\end{figure}

\begin{description}
    \item[\textsc{Involution}] We require $\pi_l^2=\mathrm{id}$ in every transition.
    \begin{equation}
        \nextvar{\nextvar{v}{l}}{l} = v \qquad \forall v\in\setV,\ l\in\Lall\setminus\{\text{last}\}. \label{eq:involution}
    \end{equation}
\end{description}
An involution consists only of fixed points and $2$-cycles, so no cycle of length three or more survives [\figpanel{fig:formulations}{a}]. Since the \textsc{Moves} constraint [\eqref{eq:moves}] places every $2$-cycle on an edge, the moved pairs form a matching, and the transition fits in one SWAP layer. The formulation adds $O(|\Lall|\,|\setV|)$ auxiliary variables and the same order of constraints.

\subsubsection{Restriction to a feedback vertex set}
\label{sec:fvs}

The constraint in \eqref{eq:involution} can fail only at a physical qubit that lies on a cycle of $G$, since a cycle of length three or more in $\pi_l$ runs along a cycle of $G$ (\secref{sec:cyclic-transitions}). It is therefore enough to impose it on a \emph{feedback vertex set} $F\subseteq\setV$, a set of vertices containing at least one vertex of every cycle of $G$: every cyclic $\pi_l$ passes through some $v\in F$, and~\eqref{eq:involution} fails there. This reduces the number of added constraints to $O(|\Lall|\,|F|)$. We compute a feedback vertex set once per coupling graph with a greedy heuristic; on all coupling graphs used here it has minimum size, which we verify by exhaustive search. On square-lattice grids it contains about a quarter of the physical qubits; on the 19-qubit heavy-hex layout we also use for benchmarking, a single one. The resulting \emph{feedback-vertex-set (FVS) variant} is logically equivalent to the full formulation with fewer constraints; \secref{sec:encoding-ablation} compares the two.

\subsection{Edge-activation formulation}
\label{sec:edge-activation}

The edge-activation formulation starts from what distinguishes a SWAP from a longer cycle in the movement graph: a SWAP along an edge $\{u,v\}$ uses both of its arcs, one occupant going $u\to v$ and the other $v\to u$, whereas a cycle of length three or more uses only one arc of each of its edges [\figpanel{fig:formulations}{b}]. The formulation therefore records which arcs are used. For each logical qubit $q$, arc $(u,v)\in A$ and transition $l$, a move indicator records whether $q$ traverses that arc,
\begin{equation}
    \moveind{q}{(u,v)}{l} = 1 \iff \bigl(\loc{q}{l}, \loc{q}{l+1}\bigr) = (u,v)
 \qquad \forall q\in\setQ,\ (u,v)\in A,\ l\in\Lall\setminus\{\text{last}\}, \label{eq:move-ind}
\end{equation}
and an arc indicator records whether any qubit does, i.e., whether $u\to v$ is an arc of the movement graph,
\begin{equation}
    \edgeact{(u,v)}{l} = \bigvee_{q\in\setQ} \moveind{q}{(u,v)}{l} \qquad \forall (u,v)\in A,\ l\in\Lall\setminus\{\text{last}\}. \label{eq:arc-act}
\end{equation}
Matching-consistency becomes the constraint that arc activation is symmetric.
\begin{description}
    \item[\textsc{Edge Activation}] An arc is active if and only if its reverse is active in the same transition.
    \begin{equation}
        \edgeact{(u,v)}{l} = \edgeact{(v,u)}{l} \qquad \forall (u,v)\in A,\ l\in\Lall\setminus\{\text{last}\}. \label{eq:arc-sym}
    \end{equation}
\end{description}
Both directions of \eqref{eq:move-ind} and \eqref{eq:arc-act} are needed: if an arc indicator could be set without an actual move, a cycle would satisfy \eqref{eq:arc-sym} through spuriously activated reverse arcs. With them, $\pi_l(u)=v$ implies $\pi_l(v)=u$ whenever $u\neq v$, so the transition consists of disjoint transpositions along edges, whose pairs form a matching. Nannicini et al.\ impose the same reciprocity in their BIP, where move indicators are decision variables rather than derived from location variables: for every arc, the number of idle qubits that traverse it equals the number that traverse its reverse~\cite[Eq.~(2)]{nanniciniOptimalQubitAssignment2022}. The formulation adds $O(|\Lall|\,|\setQ|\,|A|)$ Boolean variables, far more than the $O(|\Lall|\,|\setV|)$ of the involution formulation. For example, on a \grid{4}{4} grid, there are 768 move indicators per transition against 16 destination variables.

\subsection{Swap-count tiebreaker}
\label{sec:tiebreaker}

Depth-optimal routings are far from unique: many arrangements of SWAPs fit within the same number of layers. A natural secondary objective prefers the one with the fewest SWAP gates. However, the matching-relaxed model~\cite{boothCPRouting} cannot measure this count faithfully: a $k$-cycle moves $k$ logical qubits but needs at least $k-1$ SWAPs [\appref{app:cyclic-perms}; for $k=4$, see \figpanel{fig:cycle-vs-matching}{a}]. Matching-consistency removes this obstacle. Once every transition consists of disjoint $2$-cycles, each SWAP moves exactly two logical qubits (or ancillas), and counting moves counts SWAPs.

The involution formulation exposes these moves directly. The moved indicator, a reified disequality,
\begin{equation} 
    \movedvar{v}{l} \iff \nextvar{v}{l} \neq v \qquad \forall v\in\setV,\ l\in\Lall\setminus\{\text{last}\} \label{eq:moved} 
\end{equation}
is $1$ for exactly the two endpoints of each transposition, so summing it over all transitions and physical qubits counts every SWAP twice, $\sum_{l,v}\movedvar{v}{l} = 2\,(b_1+b_2+b_3)$. Here $b_1$ counts the SWAPs in swap layers, $b_2$ those in gate-parallel transitions, and $b_3$ those merged into a gate (\figref{fig:layering} shows all three). A merged SWAP costs neither depth nor gates under the $\mathrm{SU}(4)$ cost model, so counting it would bias the tiebreaker against the cheaper realization. We therefore subtract the merges. Let $\mergeind{l}{p}{q}\in\{0,1\}$ indicate that the gate on $\{p,q\}$ at layer $l$ absorbs a SWAP, i.e., that $p$ and $q$ exchange physical qubits in the following gate-parallel transition. Each merge moves exactly its two gate qubits, so the \emph{merge-excluded swap activity}
\begin{equation}
    \Phi \;=\; \sum_{l,v} \movedvar{v}{l} \;-\; 2\!\!\sum_{l\in\Lgate}\sum_{(p,q)\in G^l}\!\!\mergeind{l}{p}{q} \;=\; 2\,(b_1 + b_2) \label{eq:phi}
\end{equation}
is twice the number of SWAP gates actually emitted. The subtraction is exact because \textsc{Merge} [\eqref{eq:merge}] lets the qubits of a gate stay or exchange only with each other: in a gate-parallel transition, every SWAP is either between the two qubits of a gate (a merge, both endpoints subtracted) or between idle qubits (kept), never mixed.\footnote{The correction has to be applied in aggregate. The moved indicators are indexed by physical qubit, whereas a merge is named by its logical pair $\{p,q\}$, whose physical qubits are decision variables. Which indicators to omit is therefore unknown when the model is built.} The count adds only $O(|\Lall|\,|\setV|)$ Boolean indicators of \eqref{eq:moved}. In the edge-activation formulation, the arc indicators~\eqref{eq:arc-act} play the same role: a SWAP switches on both arcs of its edge, so $\sum_{l,a}\edgeact{a}{l}$ again counts every SWAP twice.

Adding a constraint that the model already implies can help a CP solver detect incompatible assignments earlier and hence speed up solving. Merged SWAPs exchange qubits in disjoint pairs, so in each gate-parallel transition at least twice as many qubits move as there are merged SWAPs. We state this \emph{per-transition merge--move bound} explicitly:
\begin{equation}
    \sum_{v\in\setV}\movedvar{v}{l} \geq 2\sum_{(p,q)\in G^l}\mergeind{l}{p}{q} \qquad \forall l\in\Lgate\setminus\{\text{last}\}. \label{eq:merge-bound}
\end{equation}
For example, if at most four qubits can move in a transition, the solver can rule out a third merge before it fixes the individual qubit destinations. Without the bound, merge and moved indicators are linked only indirectly, through the location variables $\loc{q}{l}$, so the solver can take the merge discount in $\Phi$ before it has established the corresponding moves. Its lower bound on $\Phi$ then starts at $-2$ times the number of merge indicators and can remain negative even after a solution with $\Phi=0$ has been found. Posting the bound per transition, rather than once for the total, prevents surplus movement in one transition from offsetting an impossible discount in another. For edge activation, the sum of directed-arc indicators replaces the moved indicators. We add the bound whenever $\Phi$ is part of the objective~\eqref{eq:lex}, and omit it under the depth-only objective~\eqref{eq:objective}.

Our lexicographic objective first minimizes the number of active swap layers. Among solutions tied on that count, it minimizes the number of unmerged SWAPs. We encode these priorities as
\begin{equation}
    \min\; W\sum_{l\in\Lswap}\swapind{l} \;+\; \Phi, \qquad W > \max\Phi, \label{eq:lex}
\end{equation}
where $W$ exceeds the number of indicators in the count [$|\setV|(|\Lall|-1)$ moved indicators, or $|A|(|\Lall|-1)$ arc indicators] and hence any attainable $\Phi$, so that depth strictly dominates. The tiebreaker has a price in solve time, since the solver must also prove $\Phi$ minimal among all depth-optimal solutions. On the $270$ instances run under both objectives (\secref{sec:encoding-ablation} and \appref{app:depth-only}), the FVS variant proves the depth optimum on 269 and the lexicographic optimum on 255. On the 255 instances proved under both objectives, the lexicographic solve takes a median of 2.6 times longer. The lexicographic objective is plausibly the most relevant one in practice and is therefore used in the ablation of \secref{sec:encoding-ablation} and later experiments.

\subsection{Experimental setup} 
\label{sec:experimental-setup}

In the numerical studies of the next section, we mainly use two families of randomized circuits. The \emph{random circuits} are generated by Qiskit's \texttt{random\_circuit}~\cite{javadi-abhariQuantumComputingQiskit2024} with one- and two-qubit gates and then simplified by Qiskit's level-3 optimization, without layout or routing. Their \emph{requested depth} is the depth passed to the generator, before optimization and $\mathrm{SU}(4)$ consolidation. The generator draws the fraction of two-qubit gates once per circuit, so circuits of equal requested depth vary widely in two-qubit gate count. Our \emph{square circuits} follow the layer structure used by Booth~\cite{boothCPRouting} and in quantum-volume benchmarks~\cite{crossValidatingQuantumComputers2019,nanniciniOptimalQubitAssignment2022}. Each circuit has as many layers as qubits. In each layer, we pair qubits at random and apply one CNOT per pair, leaving one qubit idle when the width is odd. In \secref{sec:certified-gap}, we also use structured circuits from quantum algorithms provided by MQT Bench~\cite{quetschlichMQTBenchBenchmarking2023}.

\begin{figure}
    \centering
    \begin{tikzpicture}[
            q/.style={circle, fill=black, inner sep=0pt, minimum size=3.2pt},
            e/.style={black!60, line width=0.9pt},
            lab/.style={font=\footnotesize\bfseries, anchor=south},
            x=4.2mm, y=4.2mm]
        \begin{scope}[x=3.6mm]
            \foreach \i in {0,...,8} \node[q] (l\i) at (\i,1) {};
            \foreach \i [evaluate=\i as \j using int(\i+1)] in {0,...,7} \draw[e] (l\i) -- (l\j);
            \node[lab] at (4,3.6) {(a) Line (9)};
        \end{scope}
        \begin{scope}[xshift=42mm]
            \node[q] (s0) at (1,1) {};
            \foreach \x/\y [count=\k] in {0/0,2/0,0/2,2/2} {\node[q] (s\k) at (\x,\y) {}; \draw[e] (s0) -- (s\k);}
            \node[lab] at (1,3.6) {(b) Star (5)};
        \end{scope}
        \begin{scope}[xshift=63mm]
            \foreach \x in {0,...,3} \foreach \y in {0,...,2} \node[q] (g\x\y) at (\x,\y) {};
            \foreach \x in {0,...,3} \draw[e] (g\x0) -- (g\x1) -- (g\x2);
            \foreach \y in {0,...,2} \draw[e] (g0\y) -- (g1\y) -- (g2\y) -- (g3\y);
            \node[lab] at (1.5,3.6) {(c) Grid (\grid{3}{4})};
        \end{scope}
        \begin{scope}[xshift=94mm]
            \foreach \n/\x/\y in {
                    9/1.951/3, 13/0.652/2.25, 14/0.652/0.75, 10/1.951/0.75,
                    15/3.25/2.25, 16/3.25/0.75,
                    11/4.549/2.25, 17/5.848/2.25, 18/5.848/0.75, 12/4.549/0,
                    3/2.601/2.625, 0/1.301/2.625, 1/0.652/1.5, 4/3.25/1.5,
                    7/5.848/1.5, 8/5.199/0.375, 5/3.900/0.375,
                    2/0/0.375, 6/6.498/2.625}
            \node[q] (h\n) at (\x,\y) {};
            \draw[e] (h2) -- (h14) -- (h10) -- (h16) -- (h5) -- (h12) -- (h8) -- (h18) -- (h7) -- (h17) -- (h6);
            \draw[e] (h14) -- (h1) -- (h13) -- (h0) -- (h9) -- (h3) -- (h15) -- (h11) -- (h17);
            \draw[e] (h15) -- (h4) -- (h16);
            \node[lab] at (3.25,3.6) {(d) Heavy-hex ($d=3$)};
        \end{scope}
    \end{tikzpicture}
    \caption{Representative coupling graphs of this study: (a)~9-qubit path, (b)~5-qubit star, (c)~\grid{3}{4} square-lattice grid (3 rows, 4 columns), and (d)~19-qubit layout of the distance-3 heavy-hexagon code. (a,\,b)~are trees and serve as controls; (c,\,d)~contain cycles and therefore admit cyclic transitions.}
    \Description{Four coupling-graph examples: a nine-qubit line, a five-qubit star, a three-by-four grid, and a nineteen-qubit distance-3 heavy-hex layout. The first two are trees; the latter two contain cycles.}
    \label{fig:topologies}
\end{figure}
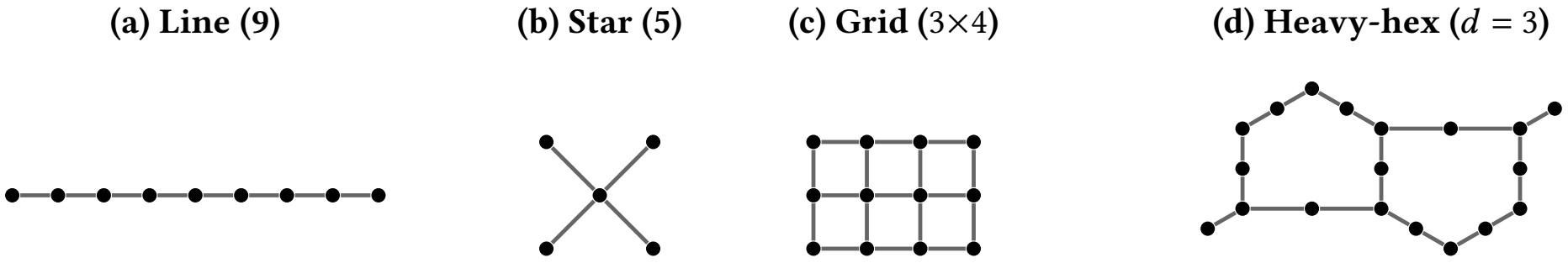

We solve all CP models and the BIP with CP-SAT~\cite{perronCPSAT2025} (OR-Tools 9.15) with eight threads on an AMD EPYC 9354 and a \SI{300}{\second} time budget, extended to \SI{600}{\second} for the horizon experiments in \appref{app:horizon}. We measure realized depth on the circuit decoded from the solver's output. A transition that is a matching becomes one layer of parallel SWAPs; a cyclic transition is decoded into the fewest layers of parallel SWAPs on $G$ that realize it, with minimality proved on every instance. The routed circuit is then re-consolidated into $\mathrm{SU}(4)$ blocks and its depth counted in two-qubit layers.

We limit our study to seven coupling graphs (\figref{fig:topologies}): the 9-qubit path graph and 5-qubit star graph as coupling graphs without cycles; four square-lattice grids with 8 to 16 qubits (\grid{2}{4}, \grid{3}{3}, \grid{3}{4} and \grid{4}{4}; rows$\mathord{\times}$columns), hereafter simply \emph{grids}; and the 19-qubit layout of the distance-3 heavy-hexagon code~\cite{chamberlandTopologicalSubsystemCodes2020} generated by Qiskit's \texttt{CouplingMap.from\_heavy\_hex(3)}, hereafter the \emph{heavy-hex graph}. Only the star and the heavy-hex graph have maximum matchings that leave more than one qubit uncovered, so only on these two can a gate layer exceed the matching number and be split (\secref{sec:routing-problem}).

We used Claude Code and Codex throughout the implementation and experimental workflow. The tools assisted in implementing the matching-consistent CP formulations, reproducing Booth's matching-relaxed CP model, and implementing the independent BIP model used for comparison. They also assisted in running the numerical experiments, analyzing the resulting data, and generating the figures.

\section{Exact routing in practice}
\label{sec:practice}

In this section, we first establish the cost of cyclic transitions by measuring the realized depth of both the matching-relaxed and the matching-consistent models on the same instances. We then compare the different encodings of the matching-consistent model on how quickly and how often the solver proves optimality. Finally, we validate the selected configuration against an independent exact formulation and compare the realized depths of the circuits it returns with those produced by SABRE. Unless stated otherwise, we use the FVS variant of the matching-consistent CP model on coupling graphs with cycles and full involution on trees. In both cases, we enable symmetry breaking, minimize the lexicographic objective~\eqref{eq:lex}, and impose the merge--move bound~\eqref{eq:merge-bound}.

\subsection{Realized-depth penalty of cyclic transitions}
\label{sec:cyclic-frequency}

Analyzing the cost of cyclic transitions has two sides: how often the optimal solution found by the relaxed model has a cyclic transition, and how large the implementation cost is in additional layers. In \appref{sec:cycle-incidence}, we find that the fraction of matching-relaxed optima with a cyclic transition generally increases with circuit size on grids. At requested depths of 15 or more, this fraction is at least two thirds on every grid tested. The acyclic control graphs never contain cyclic transitions, as expected. 

The under-counting of auxiliary layers in cyclic transitions is paid for in additional layers (and SWAPs) when the CP solution is decoded into the routed circuit. We therefore compare the realized depth of the circuits returned by the relaxed and consistent models on the same instances, both under the depth-only objective. For this study, we employ the full involution encoding for the consistent model, and we use two tree controls, four grids, and the heavy-hex graph (\figref{fig:topologies}).
We request random-circuit depths of $5,10,\ldots,30$, stopping at $25$ on the \grid{3}{4} grid and $10$ on the \grid{4}{4} grid. On heavy-hex, we use depths $4,5,6$. We use square circuits on the five graphs with at most $12$ qubits. We generate 100 instances per coupling graph and requested depth for random circuits, and 100 per coupling graph for square circuits. We include only instances that both models solve to proven optimality ($3292$ random, $500$ square).

\begin{figure}
    \centering
    \includegraphics[width=\linewidth]{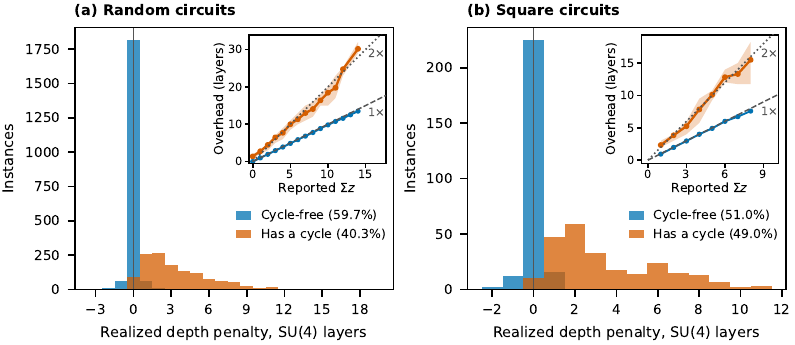}
    \caption{Realized-depth penalty $\Delta = d(\text{matching-relaxed}) - d(\text{matching-consistent})$ in $\mathrm{SU}(4)$ layers, per instance solved to optimality by both models (depth objective, merging on), split by whether the matching-relaxed solution contains a cycle. 
    (a)~Random circuits; 
    (b)~square circuits. 
    The insets show mean realized routing overhead (realized depth minus $|\Lgate|$) for matching-relaxed solutions, grouped by reported swap-layer count $\sum_l \swapind{l}$ and cycle status. Shading shows the interquartile range for solutions with cycles. Groups with fewer than five instances are omitted. The dashed line marks equality and the dotted line twice the reported value; no cycle-free solution lies above the dashed line.}
    \Description{Histograms compare the realized depths of matching-relaxed and matching-consistent circuits. For both random and square circuits, the differences cluster near zero when the relaxed solution is cycle-free. With cycles, the relaxed circuits are deeper on average. Insets compare realized routing overhead with the reported number of active swap layers.}
    \label{fig:paired-penalty}
\end{figure}

Figure~\ref{fig:paired-penalty} plots the difference in realized depth between the matching-relaxed and matching-consistent solutions for each instance, grouped by whether the relaxed solution contains a cycle. With cycles, the matching-relaxed circuit is deeper by about 3.6 $\mathrm{SU}(4)$ layers on average in both circuit families. 

When the matching-relaxed solution is cycle-free, both models attain the same objective value, but their realized depths can still differ. This discrepancy reflects a limitation of the depth objective shared by both CP models. Equally optimal solutions differ in how many of their swap layers pack into adjacent gate layers, and the objective does not guide the solver's choice among them (\secref{sec:routing-problem}). This appears in \figref{fig:paired-penalty} as a small jitter, symmetric about zero. 

For the matching-relaxed solutions, the insets of \figref{fig:paired-penalty} compare the realized routing overhead $O = D - |\Lgate|$ with the number of active swap layers reported by the model, $\sum_{l\in\Lswap}\swapind{l}$. Here, $D$ is the realized depth of the routed circuit and $|\Lgate|$ is the number of input gate layers.
For the matching-relaxed model, the realized routing overhead exceeds the reported swap-layer count on \SI{38}{\percent} of random instances and \SI{48}{\percent} of square instances.
Every solution whose overhead exceeds the reported swap-layer count contains a cycle.
For cycle-containing solutions with a positive reported count, the overhead is roughly twice that count (dotted line in the insets).

\subsection{Encoding comparison and ablation}
\label{sec:encoding-ablation}

As noted in \secref{sec:cp-model}, encodings that admit the same routings can differ in solver performance because they expose different implications during search and those implications can differ in cost to derive. 
To see how much this matters in practice, we compare how quickly each encoding proves optimality, both with and without symmetry breaking. This comparison guides our choice of configuration for the remaining benchmarks.

\begin{figure}
    \centering
    \includegraphics[width=\linewidth]{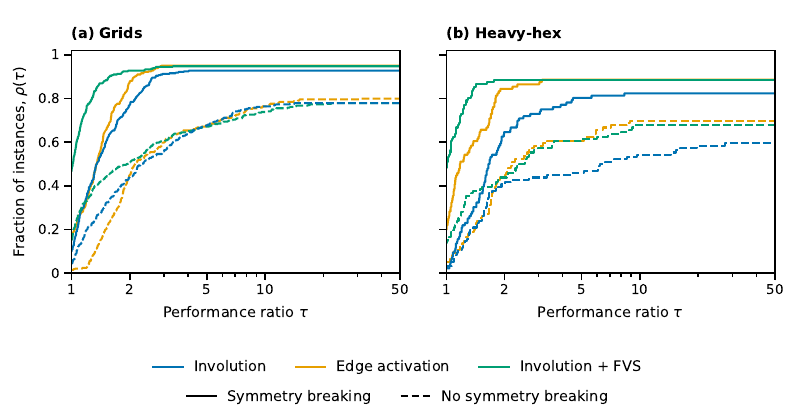}
    \caption{Dolan--Mor\'e performance profiles for the encoding ablation under the lexicographic objective~\eqref{eq:lex} (\SI{300}{\second} budget).
    (a)~\grid{3}{3}, \grid{3}{4}, and \grid{4}{4} grids pooled ($n=343$);
    (b)~Heavy-hex graph ($d=3$) ($n=96$). Every attempted instance remains in the denominator, including those no configuration proves; instances are weighted equally.}
    \Description{Performance profiles compare six encoding and symmetry-breaking configurations on pooled grids and heavy-hex. Higher curves indicate more instances proved within a given factor of the fastest solve. The FVS variant with symmetry breaking is most often fastest.}
    \label{fig:encoding-ablation}
\end{figure}

Figure~\ref{fig:encoding-ablation} compares the two formulations (involution and edge activation) of our matching-consistent solver and the FVS variant, each with and without symmetry breaking [\eqref{eq:symmetry}], under the lexicographic objective~\eqref{eq:lex}. All six configurations include the merge--move bound~\eqref{eq:merge-bound} and admit the same solutions, so they differ only in solver performance. Differences show only on instances hard enough to stress the solver. Easy instances are proved within seconds by every configuration, and much harder ones exhaust the budget in all of them. We therefore use random circuits on the four largest coupling graphs with cycles, the \grid{3}{3}, \grid{3}{4}, and \grid{4}{4} grids and the 19-qubit heavy-hex graph, from 9 to 19 physical qubits. On each graph we choose depths at which the configurations separate. We exclude circuits without two-qubit gates, which need no routing, and keep those that need no SWAPs, which are routed by finding a suitable initial mapping. 
We benchmark all six configurations on the same 439 instances.

We report the results as performance profiles~\cite{dolanBenchmarkingOptimizationSoftware2002}. For each instance, we divide a configuration's solve time by that of the fastest configuration on the same instance; an instance it does not prove within the budget gets an infinite ratio. The plotted profile $\rho(\tau)$ is the fraction of instances on which this ratio is at most $\tau$, that is, the cumulative distribution of a configuration's slowdown relative to the best. Its value at $\tau=1$ is the fraction of instances on which the configuration is fastest, and its plateau at large $\tau$ is the fraction it proves within the budget. The farther left a curve reaches a given fraction of instances $\rho(\tau)$, the faster the configuration is relative to the best. The higher it plateaus, the more instances it proves optimal within the budget.

Figure~\ref{fig:encoding-ablation} shows that the FVS variant with symmetry breaking is fastest on \SI{47}{\percent} of the grid instances and \SI{48}{\percent} of the heavy-hex instances. With symmetry breaking (solid lines), edge activation and the FVS variant prove \SI{93.6}{\percent} and \SI{93.4}{\percent} of instances optimal, respectively, compared with \SI{90.4}{\percent} for full involution. Their median solver wall times across all attempts are 8.5, 7.7, and \SI{9.2}{\second}, respectively. Symmetry breaking increases the proved fraction by 16--18 percentage points for each encoding.

To assess the impact of the merge--move bound, we disable it while keeping symmetry breaking enabled. The ranking then changes: the FVS variant proves only \SI{71.8}{\percent} of instances, compared with \SI{83.1}{\percent} for edge activation and \SI{87.9}{\percent} for full involution. Where both versions prove optimality, the bound reduces the geometric-mean solve time to 0.30, 0.48, and 0.74 times its value without the bound, respectively. The FVS variant benefits most from the additional bound. One possible explanation is that it enforces reciprocal movement explicitly at fewer physical qubits, so it benefits more from a direct link between merges and movement in each transition.

We repeat the three configurations with symmetry breaking at two additional solver seeds. Across the three seeds, FVS and edge activation both prove an average of \SI{93.5}{\percent} of instances, compared with \SI{90.2}{\percent} for full involution. Where both prove optimality, the geometric-mean FVS-to-involution time ratio is 0.76 over 1186 paired attempts. Of the two leading configurations, the FVS variant is more often the fastest and has the lower median time, so we use it for the subsequent evaluation.

The advantage of the FVS variant in the ablation does not necessarily extend to solution quality when the time budget runs out. In a broader comparison of the 3819 non-trivial instances of \secref{sec:practice} and \appref{app:frontier}, with one solver seed per instance, FVS and full involution prove \SI{71.4}{\percent} and \SI{71.2}{\percent} optimal, respectively. But among the 1061 instances for which both return solutions without proving optimality, full involution uses fewer active swap layers on 521 instances and FVS on 161; the rest are tied. This result suggests that full involution finds good solutions sooner, while FVS proves optimality faster. Full involution may be preferable when solution quality within a fixed time limit matters, or as part of an anytime solver that returns the best solution found so far when interrupted.

The FVS of a graph without cycles is empty. We nevertheless retain the full involution constraints on trees, although matching-consistency does not require them there. Omitting them leaves seven additional instances unproved in a comparison on 294 line instances, using one solver seed and the same lexicographic objective, symmetry breaking, merge--move bound, and \SI{300}{\second} budget.

\subsection{Validation against an independent exact formulation}
\label{sec:bip}

Having enforced that every swap layer is executable, we ask whether our model recovers the same minimum number of active swap layers as an independent exact formulation. We use the binary integer program (BIP) of Nannicini et al.~\cite{nanniciniOptimalQubitAssignment2022}, which represents each SWAP by a pair of opposite moves along a coupling edge.
We configure it for the same fixed-schedule problem and cost model, with SWAP merging, and solve both on random circuits of depth 5 to 30 on the seven benchmark coupling graphs, with 50 seeds per cell (2100 instances), under the lexicographic objective~\eqref{eq:lex}. On all 1495 instances that both prove optimal, the matching-consistent model and the BIP report the same number of active swap layers. Their realized depths differ on 130 of these instances (\SI{8.7}{\percent}) because an active swap layer does not always lengthen the critical path (\secref{sec:routing-problem}).

The relaxed model also agrees with the BIP on most of the 1427 instances that both prove optimal. On the remaining \SI{5.7}{\percent}, all on grids, it reports fewer active swap layers.\footnote{Results for the relaxed model come from \secref{sec:cyclic-frequency}, where both CP models are solved under the depth-only objective; 1600 of the 2100 instances appear in both experiments. The lexicographic objective minimizes depth first, so its number of active swap layers equals the depth-only optimum.} Every one of these solutions with fewer active swap layers contains at least one cyclic transition, as \secref{sec:cyclic-transitions} predicts: without one, it would be a solution of the matching-consistent model and could not report less.
Agreement with the BIP is still no guarantee that the returned circuit attains the reported depth. Among the instances of \secref{sec:cyclic-frequency} whose relaxed solution contains a cycle, the relaxed model reports the matching-consistent optimum yet returns a deeper circuit on \SI{67}{\percent} of random and \SI{62}{\percent} of square instances.

\begin{figure}
    \centering
    \includegraphics[width=\linewidth]{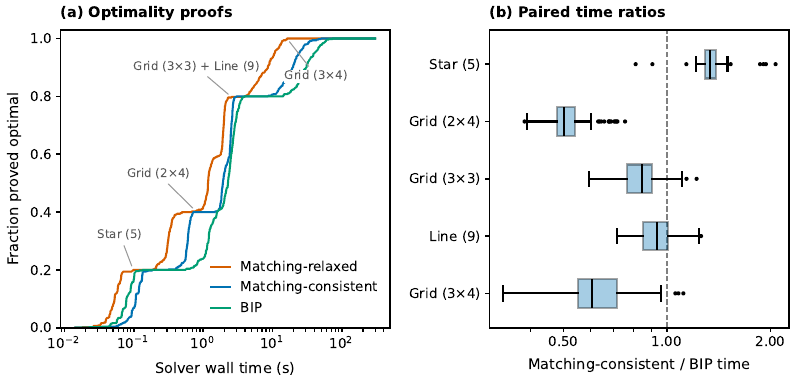}
    \caption{Solve times on square circuits, with 100 instances on each of five coupling graphs, under the depth-only objective~\eqref{eq:objective} and a \SI{300}{\second} budget. 
    (a)~Fraction proved optimal against actual solver wall time on a logarithmic axis; all 500 attempts per formulation remain in the denominator. Labels mark the starts of plateaus in the matching-relaxed curve; the \grid{3}{3} grid and line timings overlap, with one late grid solve beyond their shared plateau. 
    (b)~Paired matching-consistent/BIP time ratios by coupling graph. All attempts are proved optimal, so no pair is excluded. The matching-relaxed curve measures proof of its relaxed objective, which need not represent realizable depth.}
    \Description{The left panel shows how the fraction of square-circuit instances proved optimal grows over time for both CP models and the BIP. The box plots on the right show paired ratios of matching-consistent CP time to BIP time. The median is below one on every graph except the star.}
    \label{fig:square-solve-times}
\end{figure}

To measure the solve-time cost of enforcing matching consistency, we compare the three formulations on a separate set of 500 square-circuit instances (\figpanel{fig:square-solve-times}{a}). We use the depth-only objective~\eqref{eq:objective} for all three models because the matching-relaxed model cannot count unmerged SWAPs faithfully.
All three formulations prove every instance optimal, and our matching-consistent model and the BIP agree on the objective value throughout. The matching-consistent model takes a median of 1.8 times the matching-relaxed model's time when paired by instance. Even with this additional solve time, the matching-consistent model is faster than the BIP on \SI{73}{\percent} of instances, with a median paired time ratio of 0.83. The ratio depends on topology [\figpanel{fig:square-solve-times}{b}]: its median is 0.50, 0.85, and 0.61 on the \grid{2}{4}, \grid{3}{3}, and \grid{3}{4} grids, respectively, 0.93 on the line, and 1.34 on the star, where both solve in about \SI{0.1}{\second}.

Appendix~\ref{app:depth-only} reports a random-circuit comparison, where the relative speed also depends on topology and the BIP leads on heavy-hex.

\subsection{Comparison with SABRE}
\label{sec:certified-gap}
Having validated our CP model against the BIP, we now compare the realized depths of the circuits it returns with those produced by SABRE, the default heuristic router in Qiskit.
Such comparisons between exact and heuristic methods are valuable tools for estimating the optimality gap and the headroom of the examined heuristics.

\begin{figure}
    \centering
    \includegraphics[width=\linewidth]{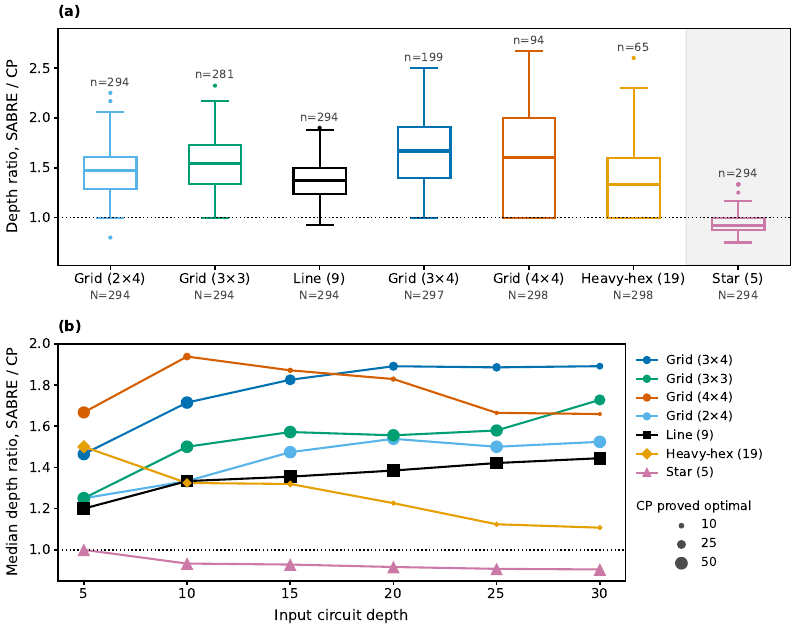}
    \caption{Depth ratio of SABRE to our matching-consistent model on random circuits. We test 300 random instances per graph and exclude 31 zero-depth circuits across all graphs. 
    (a)~Instances the CP model proves optimal for the input gate-layer schedule, per coupling graph. The counts $n$ and $N$ give the numbers of certified optimal instances and total instances, respectively.
    (b)~Median of the per-instance ratio over all returned circuits, per coupling graph and input circuit depth. On the 5-qubit star [shaded in (a)], the CP model is limited by the pre-routing fixed gate layers, while SABRE is free to adapt the gate schedule.}
    \Description{Box plots compare realized SABRE-to-CP depth ratios on instances certified by CP. A second panel plots median ratios over all returned circuits by input depth. Ratios generally exceed one outside the star topology, where SABRE often returns shallower circuits.}
    \label{fig:certified-gap}
\end{figure}

Figure~\ref{fig:certified-gap} plots the depth ratio of SABRE to our matching-consistent CP router on random circuits, with values above $1$ indicating that the CP circuit is shallower. 
Figure~\figpanelNoPrefix{fig:certified-gap}{a} includes only certified instances, while \figpanel{fig:certified-gap}{b} also includes the best feasible solutions found before the time budget expires on instances for which the solver does not prove optimality.
On the 1227 instances proved optimal on graphs other than the star [\figpanel{fig:certified-gap}{a}], the median SABRE circuit is 1.48 times as deep as the CP circuit, a median excess of six $\mathrm{SU}(4)$ layers. The median ratio lies between 1.33 and 1.67 on every coupling graph, and SABRE is shallower on only two of these instances. As before, this likely arises because some SWAPs leave the critical path unchanged, which neither SABRE nor our model accounts for.

The fraction of instances proved optimal within the time budget generally decreases with circuit depth and coupling-graph size (\appref{app:frontier}). 
Restricting the comparison to certified instances thus favors shallower circuits and smaller coupling graphs.
Figure~\figpanelNoPrefix{fig:certified-gap}{b} also compares all returned circuits, proved or not, against input circuit depth. On the grids the advantage of the CP router grows or holds with depth, reaching median ratios of 1.5 to 1.9. On the heavy-hex graph it narrows from 1.5 at depth~5 to about 1.1 at depths 25 and 30, in the region where the model rarely proves optimality, so the remaining instances tend to be those with small routing cost.

The 5-qubit star graph is the exception. On \SI{69}{\percent} of its 294 certified instances, SABRE returns a shallower circuit than the CP router. This does not contradict optimality for the input gate-layer schedule: both exact models keep that schedule fixed and agree on the optimum (\secref{sec:bip}), whereas SABRE may reschedule gates. On the star, the schedule matters more than elsewhere. Every edge is incident to the center, so no two two-qubit gates act in parallel, and most gate layers of the random circuits exceed the maximum matching of size one and are split into multiple layers (\secref{sec:routing-problem}). In a separate diagnostic, we test whether this order accounts for the gap by giving the CP model the order in which SABRE executes the gates, one gate per layer. With this informed schedule, the CP router is never deeper than SABRE on the 294 instances and is shallower on \SI{35}{\percent} of them, by one to three layers. On these instances, SABRE's advantage therefore lies in its ability to schedule gates rather than in its routing. Choosing the schedule, or optimizing it jointly with the routing, is thus a natural extension of our model.

To complement the random-circuit evaluation, we also route circuits from ten MQT Bench families~\cite{quetschlichMQTBenchBenchmarking2023} onto every device large enough to host them, one instance per circuit--device pair (\tabref{tab:structured} in \appref{app:structured}). The CP model proves 61 of the 70 instances optimal, including every instance on the five smallest devices, eight on the \grid{4}{4} grid, and three on the heavy-hex graph. Among the 69 instances with a returned CP circuit, the CP router is shallower than SABRE on 41 (35 proved optimal) and equal in depth on 20, with a mean SABRE-to-CP depth ratio of 1.4.

SABRE matches the exact routers on most devices for the MQT Bench families \texttt{ghz}, \texttt{wstate}, \texttt{qnn}, and \texttt{vqe\_su2}. For \texttt{graphstate}, \texttt{qpeexact}, \texttt{qft}, \texttt{qaoa}, \texttt{qftentangled}, and \texttt{vqe\_two\_local}, the CP router is shallower on at least five of the seven devices. The largest gaps also arise in these families: on the \grid{3}{4} grid, SABRE routes \texttt{vqe\_two\_local} in 133 layers, while the schedule-optimal CP solution realizes a depth of 45. SABRE is shallower on eight instances. Six lie on the 5-qubit star, where the schedule restriction discussed above applies, and two on the heavy-hex, where the CP solution is not proved optimal.

\section{Conclusion and outlook}
\label{sec:conclusion}

We show that the layered CP formulation of depth-optimal qubit routing admits cyclic transitions on coupling graphs with cycles, although a single layer of parallel SWAPs can realize only a matching. By introducing a matching-consistent formulation, we enforce this requirement and thereby make every transition executable within its allocated layer. The involution and edge-activation formulations that we introduce, including the feedback-vertex-set variant of the former, enforce the same feasible set. Matching-consistency also permits an exact count of unmerged SWAPs, which we minimize after the number of active swap layers. A redundant merge--move bound improves the solver's treatment of this secondary objective.

Our experiments with the matching-consistent CP formulation show both the value and the limits of this extension. Our strengthened model agrees with an independent BIP on the active-layer optimum of every instance that both prove. On the tested square circuits our model retains a solve-time advantage over the BIP, while taking a median of 1.8 times the matching-relaxed model's time. The FVS variant performs well at proving optimality in the encoding ablation, but full involution more often returns better solutions on instances that neither proves. Compared with the widely used heuristic router SABRE, our CP router produces substantially shallower circuits on many tested instances, including structured circuits. These results are conditional on the tested coupling graphs, circuit families, solver configuration, and time budget.

The proven optimality of the routing produced by our solver applies to the fixed gate-layer schedule and the chosen swap-layer horizon. Realized circuit depth can be smaller than the scheduled layer count and is not itself the optimized quantity. The star-topology diagnostic shows how much the input schedule can matter: supplying SABRE's gate order removes the CP router's observed disadvantage on the tested instances. Choosing or jointly optimizing the gate schedule, and optimizing realized depth directly, are therefore natural extensions of our work here. Heuristic starting solutions could help find feasible routings within shorter budgets, while calibrated gate costs would extend the structural objective toward device-specific routing quality. For larger circuits, our CP model could serve as a subroutine in a heuristic router that optimizes successive windows of gate layers. Each solve could use the first gate layer of the next window as lookahead. Requiring its gate pairs to be adjacent under the outgoing qubit mapping would allow the next window to start from that mapping and execute its first gate layer immediately.

\section*{Code and data availability}
The code and experimental data will be released alongside this work on GitHub at \url{https://github.com/marvin-richter/cpqr} and archived on Zenodo.

\begin{acks}
We thank Harshdeep Singh for helpful discussions.
This work was supported by the Swedish Foundation for Strategic Research (grant number FUS21-0063) and the Knut and Alice Wallenberg Foundation through the Wallenberg Centre for Quantum Technology (WACQT).
AFK is also supported by the Swedish Foundation for Strategic Research (grant number FFL21-0279), the Horizon Europe programme HORIZON-CL4-2022-QUANTUM-01-SGA via the project 101113946 OpenSuperQPlus100, and the Norwegian Research Council through the Norwegian Quantum Software Center (NorQSoft, project number 361350).
Numerical results were obtained using HPC resources at the Chalmers Centre for Computational Science and Engineering (C3SE).
We also used Claude and ChatGPT to assist with manuscript writing. The authors take full responsibility for the content of this work.
\end{acks}

\bibliographystyle{ACM-Reference-Format}
\bibliography{references}

\appendix

\section{SWAP count, depth, and frequency of cyclic transitions}
\label{app:cyclic-transitions}

The matching-relaxed model counts the square rotation in \figpanel{fig:cycle-vs-matching}{a} as one swap layer. We show that a one-step rotation around a coupling cycle of length $k\geq 3$ takes a minimum of $k-1$ SWAPs. If the rotated cycle is a shortest cycle in the coupling graph, the rotation also takes $k-1$ layers. We then measure how often depth-optimal solutions returned by the matching-relaxed solver contain a cyclic transition.

\subsection{SWAP count and depth of cyclic permutations}
\label{app:cyclic-perms}

Consider a one-step rotation around a cycle of length $k$. We call the occupants initially on the cycle its \emph{participants}. Each participant must finish at the next vertex in the direction of rotation. Other occupants, the non-participants, may move during routing, under the condition that each returns to its starting vertex.

\subsubsection{SWAP count.} To see that $k-1$ SWAPs suffice, number the cycle vertices from 1 to $k$ in the direction of rotation. Move the participant initially at vertex~$k$ to vertex~1 by swapping it with the occupants at vertices $k-1,\ldots,1$, in that order. Each of these $k-1$ SWAPs moves the other participant one vertex forward, so the sequence realizes the rotation. To see why $k-1$ SWAPs are also necessary, count the cycles in the permutation of all occupants. Initially nothing has moved, so each occupant forms a cycle of length one. In the target permutation, the $k$ participants form a single cycle and every other occupant is back at its starting vertex, so the count is lower by $k-1$; in the square of \figref{fig:cycle-vs-matching}, four one-element cycles become one four-cycle. A SWAP either merges two cycles into one or splits one into two, so each SWAP lowers the count by at most one. Hence, $k-1$ SWAPs are necessary.

\subsubsection{Depth.} The sequence above gives an upper bound of $k-1$ swap layers when all SWAPs are executed sequentially. Parallel SWAPs, possibly along edges outside the cycle, might need fewer. For a lower bound, let $g$ be the length of a shortest cycle in the coupling graph (its girth). The minimum depth $D$ satisfies
\begin{equation}
    g-1 \leq D \leq k-1. \label{eq:cycle-depth}
\end{equation}
For the lower bound, suppose, for contradiction, that $D < g-1$, so that each occupant walks at most $g-2$ edges. Close each participant's walk with a return step from its destination to its starting vertex; every other walk is already closed. For each edge, count the crossings in one direction minus those in the other. Each closed walk has length below $g$, so it traces no cycle; to return to its start, it must cross back over every edge it crosses, so its net count on every edge is zero. Each SWAP crosses its edge once in each direction, so the SWAPs contribute zero as well. Hence the return steps must also have net count zero on every edge. Yet they cross each edge of the rotated cycle exactly once, all against the direction of rotation. This contradiction shows that $D\geq g-1$. 

If SWAPs are restricted to the cycle edges, the available graph has girth $k$ and the rotation takes exactly $k-1$ layers. The same depth holds on the full coupling graph whenever the rotated cycle is a shortest cycle. In particular, rotating a unit square requires three layers even within a larger square grid [\figpanel{fig:cycle-vs-matching}{a}].

\subsubsection{Perimeter 8-cyclic transition on a \grid{3}{3} grid.} 
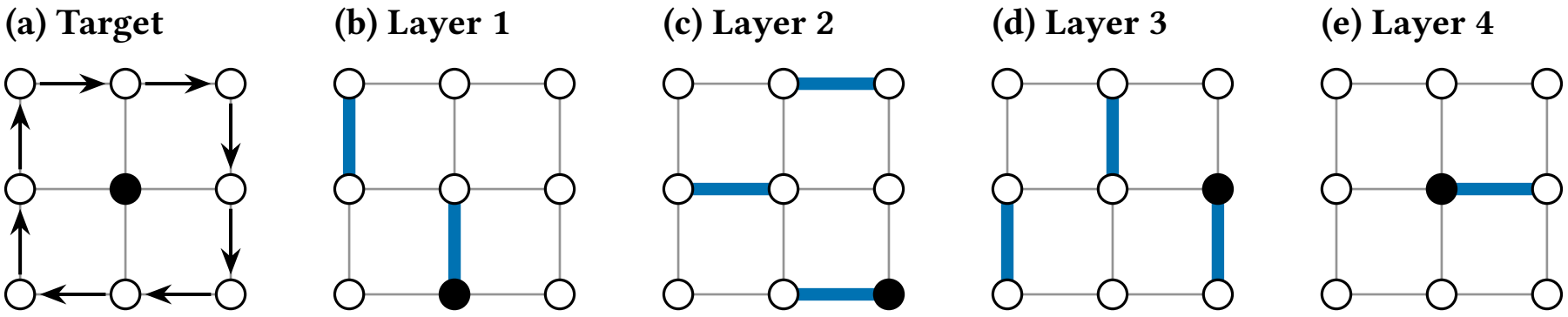
\begin{figure}
    \centering
    \begin{tikzpicture}[
            x=8mm, y=8mm,
            coupling/.style={draw=black!42, line width=0.5pt},
            swap/.style={draw=perimeterblue, line width=2.7pt},
            movement/.style={draw=black, line width=0.75pt, -{Stealth[length=2mm]}, shorten <=1.5mm, shorten >=1.5mm},
        ]
        \definecolor{perimeterblue}{HTML}{0072B2}
        \newcommand{\perimeterpanel}[4]{%
            \begin{scope}[xshift=#1]
                \node[anchor=south west, inner sep=0pt, font=\footnotesize\bfseries] at (-0.15,2.38) {#2};
                \foreach \vertex in {1,...,9}
                    \coordinate (v\vertex) at ({mod(\vertex-1,3)},{2-floor((\vertex-1)/3)});
                \foreach \u/\v in {1/3,4/6,7/9,1/7,2/8,3/9} \draw[coupling] (v\u) -- (v\v);
                #4
                \foreach \vertex in {1,...,9}
                    \draw[fill=white, line width=0.6pt] (v\vertex) circle[radius=1.1mm];
                \fill (v#3) circle[radius=1.1mm];
            \end{scope}}
        \perimeterpanel{0mm}{(a) Target}{5}{
            \foreach \u/\v in {1/2,2/3,3/6,6/9,9/8,8/7,7/4,4/1} \draw[movement] (v\u) -- (v\v);
        }
        \perimeterpanel{25mm}{(b) Layer 1}{8}{
            \foreach \u/\v in {1/4,5/8} \draw[swap] (v\u) -- (v\v);
        }
        \perimeterpanel{50mm}{(c) Layer 2}{9}{
            \foreach \u/\v in {2/3,4/5,8/9} \draw[swap] (v\u) -- (v\v);
        }
        \perimeterpanel{75mm}{(d) Layer 3}{6}{
            \foreach \u/\v in {2/5,4/7,6/9} \draw[swap] (v\u) -- (v\v);
        }
        \perimeterpanel{100mm}{(e) Layer 4}{5}{
            \foreach \u/\v in {5/6} \draw[swap] (v\u) -- (v\v);
        }
    \end{tikzpicture}
    \caption{One-step clockwise rotation of the eight perimeter occupants on a \grid{3}{3} grid. (a)~Arrows show the target movement. (b)--(e)~Thick edges mark the SWAPs in each layer. The filled dot follows the occupant initially at the center and shows its location after each layer. Routing along the perimeter alone takes seven layers.}
    \Description{Five three-by-three grids show the clockwise target rotation and four successive SWAP matchings. The center occupant moves to the bottom middle, bottom right, and middle right before returning to the center.}
    \label{fig:perimeter-rotation}
\end{figure}

With the center available, the girth is four, so \eqref{eq:cycle-depth} gives $3\leq D\leq 7$. Figure~\ref{fig:perimeter-rotation} shows a four-layer routing. To rule out three layers, close each walk with a return step as in the proof of the lower bound. Each closed walk then has length at most four, so only a walk around a unit square can have a nonzero net count on a perimeter edge. Each square has a perimeter edge belonging to it alone, so all four squares require distinct walks. Each of these walks comes from a perimeter occupant that visits the center. A three-layer schedule has only two intermediate placements, so at most two perimeter occupants can visit the center.

\subsection{Frequency of cyclic transitions}
\label{sec:cycle-incidence}

For each instance in \secref{sec:cyclic-frequency} that the matching-relaxed model solves to proven optimality, we check all transitions in the returned solution, including gate-parallel transitions. We count the solution once if any transition contains a cycle of length at least three.

\begin{figure}
    \centering
    \includegraphics[width=\linewidth]{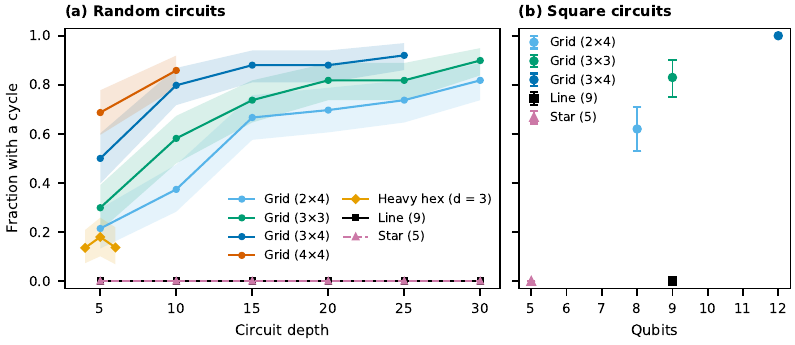}
    \caption{Fraction of depth-optimal matching-relaxed solutions containing at least one cyclic transition (CP-SAT, depth objective, SWAP merging enabled). The rate reflects which optimum the solver returns in a single run per instance, not whether a cycle-free optimum exists. 
    (a)~Random circuits versus circuit depth; 
    (b)~square circuits versus qubit count. 
    Bands and error bars: \SI{95}{\percent} bootstrap confidence intervals over instances.}
    \Description{For random circuits, the fraction of matching-relaxed optima with a cyclic transition generally rises with depth on grids. On heavy-hex it rises from about 14 percent to 18 percent and falls back to about 14 percent. For square circuits, the fraction increases with qubit count across the grids. It is zero on the line and the star in both panels.}
    \label{fig:cycle-incidence}
\end{figure}

Figure~\ref{fig:cycle-incidence} shows that cyclic transitions become more frequent on grids as circuit size increases. For random circuits, the fraction is at least two thirds on every grid tested at requested depths of 15 or more and exceeds \SI{80}{\percent} at the greatest depth tested on each grid. On heavy-hex, the fraction rises from \SI{13.5}{\percent} at depth 4 to \SI{18.0}{\percent} at depth 5 and falls to \SI{13.7}{\percent} at depth 6 (96, 89, and 73 optima, respectively). For random circuits on graphs with cycles, incidence rises with the number of two-qubit gates. At a fixed gate count, we find no clear association with depth. For square circuits, incidence increases with qubit count across the grids. Neither tree admits cyclic transitions, as \secref{sec:cyclic-transitions} predicts.

\section{Swap-layer horizon}
\label{app:horizon}

The swap-layer horizon $H$ limits the number of candidate swap layers between consecutive gate layers. A large horizon adds variables and constraints even when the extra layers go unused. A horizon that is too small can exclude feasible routings and increase the minimum number of active swap layers the model can attain. The smallest horizon that preserves the optimum depends on the instance and is generally unknown before solving. Building on the finite horizons used in previous formulations~\cite{nanniciniOptimalQubitAssignment2022,boothCPRouting}, we choose the horizon using a heuristic based on the diameter of the coupling graph. In the experiments of this appendix, we vary the horizon to test how this choice affects the optimum and solve time.

\begin{figure}
    \centering
    \includegraphics[width=\linewidth]{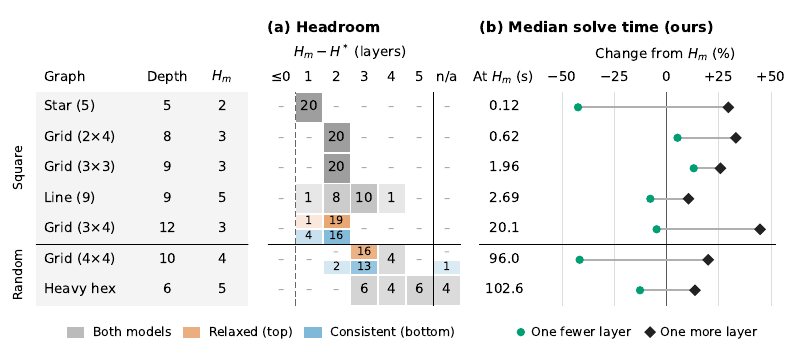}
    \caption{Sensitivity to the swap-layer horizon on 20 instances per coupling graph. Depth denotes the input depth for square circuits and the requested depth for random circuits. (a)~Number of instances by headroom $\Hmeet-\Hstar$, the difference between the meeting-rule horizon and the smallest horizon preserving the optimum. Gray cells give equal counts for both models. Split cells show the matching-relaxed count above the matching-consistent count. A dash denotes zero and n/a denotes unresolved cases. (b)~Median solve time for the matching-consistent model at $\Hmeet$ and percentage change in the median when we remove or add one layer per gap.}
    \Description{The meeting-rule horizon exceeds the minimum sufficient horizon by one to five layers in all 271 certified instance--model pairs. Nine pairs remain unresolved. Adding one layer raises the median solve time on all seven graphs. Removing one lowers it on five graphs and raises it on the two smallest grids.}
    \label{fig:horizon-sweep}
\end{figure}

Increasing $H$ preserves every feasible routing because the extra layers can remain idle. The minimum number of active swap layers therefore cannot increase with $H$. For the main experiments, we use the \emph{meeting rule} 
\begin{equation}
    \Hmeet = \lfloor \mathrm{diam}(G)/2 \rfloor + 1.
\end{equation}
The intuition is that even two qubits initially separated by the diameter of $G$ can move toward each other in parallel. We therefore allow half the diameter, rounded down, plus one additional layer for congestion.

To assess the meeting rule, we first establish the minimum number of active swap layers attainable without restricting the horizon, for the fixed gate-layer schedule. Suppose the solver proves an optimum of $Z$ active swap layers at horizon $H$. If $Z \leq H+1$, increasing the horizon cannot improve the optimum.
Any better routing would use at most $Z-1 \leq H$ active swap layers in total and hence at most $H$ in any gap. It would therefore already be feasible at horizon $H$, contradicting optimality.

Once we have certified the unrestricted optimum, we examine the results at smaller horizons to determine the smallest horizon $\Hstar$ at which we attain the same objective value. This horizon can be smaller than the one at which we obtained the certificate.
To establish minimality, we verify that horizon $\Hstar-1$, when $\Hstar>0$, is infeasible or requires more than $Z$ active swap layers.

We generate 20 instances per coupling graph, using square circuits on the five graphs with at most 12 qubits and random circuits of requested depth 10 on the \grid{4}{4} grid and 6 on heavy-hex. For each instance, we solve both models at every integer horizon from zero to a graph-dependent maximum ranging from 5 to 15.
Both models use the depth-only objective~\eqref{eq:objective} and symmetry breaking. For the matching-consistent model, we use the FVS variant on graphs with cycles and full involution on trees.

Figure~\figpanelNoPrefix{fig:horizon-sweep}{a} shows the headroom $\Hmeet-\Hstar$ for both models. We certify the optimum and determine $\Hstar$ for 271 of the 280 instance--model pairs. In all 271 cases, the meeting rule leaves at least one layer to spare, so even a horizon of $\Hmeet-1$ would have preserved the optimum. Eight pairs on heavy-hex and one on the \grid{4}{4} grid remain unresolved. 

The two models have the same $\Hstar$ on 130 of the 135 instances certified for both. On the remaining five instances (three on the \grid{3}{4} grid and two on the \grid{4}{4} grid), $\Hstar$ is one layer larger for the matching-consistent model. Allowing cyclic transitions may explain why the matching-relaxed model requires a smaller horizon in these five cases.

To assess the computational cost of this headroom, Figure~\figpanelNoPrefix{fig:horizon-sweep}{b} compares median solve times for the matching-consistent model at $\Hmeet$ and the two neighboring horizons. Each median includes all 20 instances on the graph, with timeouts counted as taking at least \SI{600}{\second}. Adding one layer per gap increases the median by \SI{11}{\percent} to \SI{45}{\percent} across the seven graphs. Removing one layer reduces the median on five graphs but increases it by \SI{5}{\percent} on the \grid{2}{4} grid and \SI{13}{\percent} on the \grid{3}{3} grid. Thus, a smaller horizon does not consistently lead to shorter solve times. It reduces the model size but may also make optimal routings harder to find.

Nannicini et al.\cite{nanniciniOptimalQubitAssignment2022} choose the horizon separately for different experiments, while Booth\cite{boothCPRouting} uses a fixed horizon of four swap layers across all instances. Our meeting rule instead adapts the horizon to the coupling graph. On the tested instances, this choice is conservative, preserving the optimum with at least one layer of headroom in every certified case. The solve-time results also suggest that reducing this headroom does not necessarily improve computational efficiency.

\section{Time to solution under a depth-only objective}
\label{app:depth-only}

Booth's matching-relaxed CP model minimizes the number of active swap layers~\cite{boothCPRouting}. Our lexicographic objective adds a second requirement: among routings that use the fewest swap layers, the solver must also prove that it has found one with the fewest unmerged SWAPs. That second proof takes additional time. To compare with Booth's formulation on the same objective, we use the depth-only objective in the square-circuit timing experiment in \secref{sec:bip}. Here we extend the depth-only timing comparison between our matching-consistent CP model and the BIP to random circuits. We also use the same instances under the two objectives to measure the solve-time cost of the tiebreaker.

The depth-only random-circuit run uses the same topology--depth cells as the encoding ablation (\secref{sec:encoding-ablation}), with 30 seeds per cell: depths 5, 10, 15, and 20 on the \grid{3}{3} grid, depth 10 on the \grid{3}{4} grid, depths 5 and 6 on the \grid{4}{4} grid, and depths 3 and 4 on the heavy-hex. This gives 270 instances per formulation, using SWAP merging and the depth-only objective \eqref{eq:objective}. The matching-consistent model uses the FVS variant; the merge--move bound is not added under this objective. These instances also supply the paired comparison with the lexicographic encoding ablation used to measure the tiebreaker's solve-time cost in \secref{sec:tiebreaker}.

\begin{table}
    \centering
    \caption{Depth-only random-circuit timing comparison. The BIP proves all 270 instances optimal; our matching-consistent CP model proves 269. Counts and median paired solver wall-time ratios include only instances both prove.}
    \label{tab:random-solve-times}
    \begin{tabular}{lrr}
        \toprule
        Coupling graph & Both proved & CP/BIP time ratio \\
        \midrule
        Grid (\grid{3}{3}) & $120$ & $0.77$ \\
        Grid (\grid{3}{4}) & $30$ & $0.72$ \\
        Grid (\grid{4}{4}) & $60$ & $1.04$ \\
        Heavy-hex ($d=3$) & $59$ & $1.86$ \\
        \midrule
        Pooled & $269$ & $0.88$ \\
        \bottomrule
    \end{tabular}
\end{table}

Table~\ref{tab:random-solve-times} qualifies the square-circuit results of \figref{fig:square-solve-times}: our matching-consistent model is faster on the two smaller grids, nearly level with the BIP on the \grid{4}{4} grid, and slower on heavy-hex. The BIP proves all 270 instances optimal; our strengthened model proves 269 and returns an unproved solution on the remaining instance. Their active-layer objectives agree on all instances that both prove.

\section{Optimality proof rates by depth and topology}
\label{app:frontier}

The solver typically finds a feasible routing before it can prove optimality. The \emph{incumbent} is the best feasible routing it has found so far under the lexicographic objective. We measure how often the solver proves optimality within the time budget as the input circuit depth and coupling graph vary.

\begin{figure}
    \centering
    \includegraphics{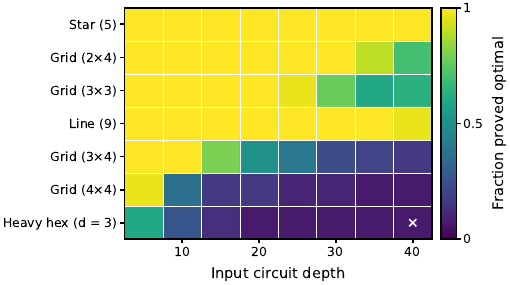}
    \caption{Fraction of instances for which the matching-consistent model proves the lexicographic optimum within a \SI{300}{\second} budget, over coupling graph and input circuit depth. Random circuits, 30 instances per cell; FVS variant with full involution on trees, symmetry breaking, and the merge--move bound. The cell marked $\times$ (heavy-hex at depth $40$) contains three instances without a solution within the budget; every other unproved instance returns the incumbent.}
    \Description{Heatmap of the fraction of random-circuit instances proved lexicographically optimal within 300 seconds, by coupling graph and requested depth. Proof coverage is high on trees and declines on larger cyclic graphs. A cross marks the heavy-hex depth-40 cell containing three attempts without a circuit.}
    \label{fig:frontier}
\end{figure}

Figure~\ref{fig:frontier} plots the fraction of instances proved optimal by our matching-consistent model over coupling graph and input circuit depth, for random circuits of depth 5 to 40 on the seven coupling graphs, with 30 instances per cell. As the number of qubits grows, the model generally proves fewer instances optimal, and the decline in coverage begins at smaller circuit depths. On the star, line, and smallest grid, with five to nine qubits, coverage remains nearly complete through depth~30. The eight-qubit grid still reaches \SI{70}{\percent} at depth~40, while the nine-qubit grid retains \SI{60}{\percent}--\SI{77}{\percent} coverage at depths 30--40. On the twelve-qubit grid, coverage falls from \SI{100}{\percent} at depth~5 to \SI{17}{\percent} at depth~40; on the largest grid and the heavy-hex graph, it reaches only \SI{37}{\percent} and \SI{27}{\percent}, respectively, at depth~10. This trend is consistent with the larger models and wider routing choices that come with more qubits and deeper circuits, although the experiment does not separate qubit count from graph structure.

The solver returns an incumbent on 532 of the 535 instances it does not prove optimal. 

\section{Structured circuits}
\label{app:structured}

We complement the random benchmarks with circuits drawn from quantum algorithms and their subroutines. The MQT Bench examples include the quantum Fourier transform, phase estimation, and variational eigensolver ansatzes for estimating ground-state energies. These examples let us compare the routers on gate patterns that arise from specific computational tasks.

Table~\ref{tab:structured} reports the structured-circuit results, with one instance per MQT Bench circuit--device pair. Measurements are stripped before routing, as they do not survive the $\mathrm{SU}(4)$ consolidation. We report depth alone, since a CP swap count is not comparable with the BIP's, and include instances for which no proof was obtained.

The BIP proves 62 of the 70 structured-circuit instances optimal, including all 61 that the CP model proves optimal. On those 61 instances, both models agree on the minimum number of active swap layers and return circuits with the same realized depth. Where neither proves optimality, their returned depths can differ: for example, 174 against 161 for \texttt{qftentangled} on the heavy-hex.

On the \grid{4}{4} grid, SABRE routes \texttt{vqe\_two\_local} in 167 layers against 61 for the optimal CP circuit. Neither exact router returns a solution within the budget for \texttt{vqe\_two\_local} on heavy-hex; SABRE returns a circuit of depth 238.

    {\small
        \newcommand{\structuredtablecaption}{%
            \caption{Realized two-qubit depth on structured circuits from MQT Bench, for our matching-consistent CP router, the exact BIP~\cite{nanniciniOptimalQubitAssignment2022}, and SABRE, on every device large enough to host the circuit. The suffix \textup{q} gives the number of physical qubits. One fixed instance per circuit--device pair; objective \texttt{lex}, \SI{300}{\second} budget. Bold marks a proved optimum, $\dagger$ a feasible solution that was not proved optimal, and small capitals a cell where no solution was returned within the budget.}\label{tab:structured}\\%
        }
        \begin{longtable}{llrrr}
\structuredtablecaption
\toprule
Circuit & Coupling graph & CP & BIP & SABRE \\
\midrule
\endfirsthead
\toprule
Circuit & Coupling graph & CP & BIP & SABRE \\
\midrule
\endhead
ghz & Star (5), 5q & \textbf{4} & \textbf{4} & 5 \\*
 & Grid ($2\mathord{\times}4$), 8q & \textbf{7} & \textbf{7} & 7 \\*
 & Grid ($3\mathord{\times}3$), 9q & \textbf{8} & \textbf{8} & 8 \\*
 & Line (9), 9q & \textbf{8} & \textbf{8} & 8 \\*
 & Grid ($3\mathord{\times}4$), 12q & \textbf{11} & \textbf{11} & 11 \\*
 & Grid ($4\mathord{\times}4$), 16q & \textbf{15} & \textbf{15} & 17 \\*
 & Heavy hex ($d=3$), 19q & \textbf{18} & \textbf{18} & 24 \\
\addlinespace
graphstate & Star (5), 5q & \textbf{7} & \textbf{7} & 7 \\*
 & Grid ($2\mathord{\times}4$), 8q & \textbf{6} & \textbf{6} & 6 \\*
 & Grid ($3\mathord{\times}3$), 9q & \textbf{4} & \textbf{4} & 5 \\*
 & Line (9), 9q & \textbf{4} & \textbf{4} & 5 \\*
 & Grid ($3\mathord{\times}4$), 12q & \textbf{6} & \textbf{6} & 7 \\*
 & Grid ($4\mathord{\times}4$), 16q & \textbf{6} & \textbf{6} & 8 \\*
 & Heavy hex ($d=3$), 19q & \textbf{5} & \textbf{5} & 7 \\
\addlinespace
qaoa & Star (5), 5q & \textbf{19} & \textbf{19} & 15 \\*
 & Grid ($2\mathord{\times}4$), 8q & \textbf{17} & \textbf{17} & 21 \\*
 & Grid ($3\mathord{\times}3$), 9q & \textbf{19} & \textbf{19} & 28 \\*
 & Line (9), 9q & \textbf{23} & \textbf{23} & 51 \\*
 & Grid ($3\mathord{\times}4$), 12q & \textbf{29} & \textbf{29} & 59 \\*
 & Grid ($4\mathord{\times}4$), 16q & 47$^\dagger$ & 45$^\dagger$ & 82 \\*
 & Heavy hex ($d=3$), 19q & 188$^\dagger$ & 128$^\dagger$ & 134 \\
\addlinespace
qft & Star (5), 5q & \textbf{14} & \textbf{14} & 13 \\*
 & Grid ($2\mathord{\times}4$), 8q & \textbf{13} & \textbf{13} & 20 \\*
 & Grid ($3\mathord{\times}3$), 9q & \textbf{15} & \textbf{15} & 33 \\*
 & Line (9), 9q & \textbf{15} & \textbf{15} & 29 \\*
 & Grid ($3\mathord{\times}4$), 12q & \textbf{21} & \textbf{21} & 47 \\*
 & Grid ($4\mathord{\times}4$), 16q & \textbf{29} & \textbf{29} & 70 \\*
 & Heavy hex ($d=3$), 19q & 40$^\dagger$ & 40$^\dagger$ & 98 \\
\addlinespace
qftentangled & Star (5), 5q & \textbf{21} & \textbf{21} & 17 \\*
 & Grid ($2\mathord{\times}4$), 8q & \textbf{15} & \textbf{15} & 28 \\*
 & Grid ($3\mathord{\times}3$), 9q & \textbf{17} & \textbf{17} & 33 \\*
 & Line (9), 9q & \textbf{17} & \textbf{17} & 36 \\*
 & Grid ($3\mathord{\times}4$), 12q & \textbf{23} & \textbf{23} & 49 \\*
 & Grid ($4\mathord{\times}4$), 16q & \textbf{31} & \textbf{31} & 79 \\*
 & Heavy hex ($d=3$), 19q & 174$^\dagger$ & 161$^\dagger$ & 86 \\
\addlinespace
qnn & Star (5), 5q & \textbf{4} & \textbf{4} & 5 \\*
 & Grid ($2\mathord{\times}4$), 8q & \textbf{7} & \textbf{7} & 7 \\*
 & Grid ($3\mathord{\times}3$), 9q & \textbf{8} & \textbf{8} & 8 \\*
 & Line (9), 9q & \textbf{8} & \textbf{8} & 8 \\*
 & Grid ($3\mathord{\times}4$), 12q & \textbf{11} & \textbf{11} & 11 \\*
 & Grid ($4\mathord{\times}4$), 16q & \textbf{15} & \textbf{15} & 17 \\*
 & Heavy hex ($d=3$), 19q & \textbf{18} & \textbf{18} & 24 \\
\addlinespace
qpeexact & Star (5), 5q & \textbf{11} & \textbf{11} & 12 \\*
 & Grid ($2\mathord{\times}4$), 8q & \textbf{18} & \textbf{18} & 27 \\*
 & Grid ($3\mathord{\times}3$), 9q & \textbf{20} & \textbf{20} & 27 \\*
 & Line (9), 9q & \textbf{20} & \textbf{20} & 30 \\*
 & Grid ($3\mathord{\times}4$), 12q & \textbf{29} & \textbf{29} & 55 \\*
 & Grid ($4\mathord{\times}4$), 16q & 42$^\dagger$ & 42$^\dagger$ & 87 \\*
 & Heavy hex ($d=3$), 19q & 53$^\dagger$ & 53$^\dagger$ & 140 \\
\addlinespace
vqe\_su2 & Star (5), 5q & \textbf{18} & \textbf{18} & 16 \\*
 & Grid ($2\mathord{\times}4$), 8q & \textbf{11} & \textbf{11} & 11 \\*
 & Grid ($3\mathord{\times}3$), 9q & \textbf{12} & \textbf{12} & 12 \\*
 & Line (9), 9q & \textbf{12} & \textbf{12} & 12 \\*
 & Grid ($3\mathord{\times}4$), 12q & \textbf{15} & \textbf{15} & 15 \\*
 & Grid ($4\mathord{\times}4$), 16q & \textbf{19} & \textbf{19} & 19 \\*
 & Heavy hex ($d=3$), 19q & 22$^\dagger$ & \textbf{22} & 28 \\
\addlinespace
vqe\_two\_local & Star (5), 5q & \textbf{48} & \textbf{48} & 38 \\*
 & Grid ($2\mathord{\times}4$), 8q & \textbf{29} & \textbf{29} & 31 \\*
 & Grid ($3\mathord{\times}3$), 9q & \textbf{33} & \textbf{33} & 82 \\*
 & Line (9), 9q & \textbf{33} & \textbf{33} & 63 \\*
 & Grid ($3\mathord{\times}4$), 12q & \textbf{45} & \textbf{45} & 133 \\*
 & Grid ($4\mathord{\times}4$), 16q & \textbf{61} & \textbf{61} & 167 \\*
 & Heavy hex ($d=3$), 19q & \textsc{unknown} & \textsc{unknown} & 238 \\
\addlinespace
wstate & Star (5), 5q & \textbf{11} & \textbf{11} & 10 \\*
 & Grid ($2\mathord{\times}4$), 8q & \textbf{9} & \textbf{9} & 9 \\*
 & Grid ($3\mathord{\times}3$), 9q & \textbf{10} & \textbf{10} & 10 \\*
 & Line (9), 9q & \textbf{10} & \textbf{10} & 10 \\*
 & Grid ($3\mathord{\times}4$), 12q & \textbf{13} & \textbf{13} & 13 \\*
 & Grid ($4\mathord{\times}4$), 16q & \textbf{17} & \textbf{17} & 17 \\*
 & Heavy hex ($d=3$), 19q & 20$^\dagger$ & 20$^\dagger$ & 24 \\
\bottomrule
\end{longtable}

    }

\end{document}